\documentclass[11pt]{article}
\usepackage[letterpaper,margin=1in]{geometry}
\usepackage[T1]{fontenc}
\usepackage[utf8]{inputenc}
\usepackage{mathptmx}
\usepackage{textcomp}
\usepackage{newunicodechar}
\newunicodechar{°}{\textdegree}
\newunicodechar{µ}{\textmu}
\newunicodechar{±}{\ensuremath{\pm}}
\newunicodechar{×}{\ensuremath{\times}}
\newunicodechar{−}{\ensuremath{-}}
\newunicodechar{α}{\ensuremath{\alpha}}
\usepackage{graphicx}
\usepackage{booktabs}
\usepackage[labelfont=bf,font=small]{caption}
\usepackage{placeins}
\usepackage{titlesec}
\usepackage[hidelinks]{hyperref}
\usepackage{xurl}
\usepackage{setspace}
\titleformat*{\section}{\Large\bfseries}
\titleformat*{\subsection}{\large\bfseries}
\titleformat*{\subsubsection}{\normalsize\bfseries}

\makeatletter
\renewcommand\@biblabel[1]{[#1]}
\makeatother

\begin{document}

\begin{center}
{\LARGE\bfseries Distance-Selective Auditory Augmentation on Wireless Hearables\par}
\vspace{1.2em}
{\large Malek Itani,$^{1,4}$ Tuochao Chen,$^{1,4}$ Arun Raghavan,$^{2,3}$ Riya Yerramilli,$^{2,3}$ Andrea S.\ Chen,$^{1}$\\
Gavriel D.\ Kohlberg,$^{2,3}$ Shyamnath Gollakota$^{1,4}$\par}
\vspace{0.8em}
{\small
$^{1}$Paul G.\ Allen School of Computer Science and Engineering, University of Washington\\
$^{2}$Virginia Merrill Bloedel Hearing Research Center, University of Washington\\
$^{3}$Department of Otolaryngology--Head and Neck Surgery, University of Washington\\
$^{4}$Hearvana AI\par}
\end{center}
\vspace{1em}

\begin{quote}
\small
The ability to selectively attend to speakers based on their distance from a listener remains a fundamental challenge for both biological and artificial auditory systems. While humans can reasonably localize sound direction, distance-based auditory segregation is poorly served by human perception, particularly in noisy, multi-talker scenarios. Existing wireless hearables fare no better: their miniature form factor limits each device to a few closely spaced microphones, and they cannot resolve multiple speakers that share the same direction but differ in distance. Here, we present the first wireless hearable system to overcome this barrier. We transform a pair of hearing aid-form-factor devices into a cooperative, deep-learning-based microphone array capable of real-time, distance-based auditory augmentation. The key challenge is that the wireless link between the left and right devices introduces communication delays up to 30\,ms, far beyond the sub-10\,ms processing windows that real-time augmentation requires. Instead of eliminating this delay, we design neural networks on each device to extract useful spatial cues from the stale audio from the opposite ear, converting a wireless constraint into a perceptual gain. Our models run on-device on a low-power AI accelerator in 5.35\,ms and suppress 1--6 out-of-distance speakers by 22.0\,dB. In speech-in-noise testing with 256 participants, including 42 with sensorineural hearing loss, our system lowered speech reception thresholds by 4--9\,dB when target and interfering talkers shared the same direction, a configuration in which directional processing offers little benefit. Listeners with hearing loss benefited as much as normal-hearing listeners, and with the real-time model and their own prescribed amplification they reported lower listening effort and higher sound quality, and preferred the processed audio on 79 of 88 trials.
\end{quote}
\vspace{1em}

\FloatBarrier
\section*{Introduction}

Miniaturized wireless hearables like earbuds, hearing aids and emerging in-ear computers have rapidly become one of the world’s most widely worn sensing platforms \cite{ref1}. These devices represent an opportunity to fundamentally reshape how humans interact in noisy environments. By selectively amplifying nearby speakers while suppressing more distant sources, hearables could reinforce natural conversational patterns and enable users to “tune in” to the people closest to them in crowded restaurants, offices or public spaces. Achieving such distance-selective auditory enhancement, however, remains unreliable even for the unaided human auditory system \cite{ref2,ref3,ref4} and so far is beyond the capability of today’s wireless hearables.

A typical earbud or hearing aid possesses only two or three microphones positioned millimeters apart, forming an aperture far too small for robust distance inference. This physical limitation has led to the assumption that real-time distance perception is challenging on fully wireless hearables.

Recent advances in neural audio processing have demonstrated that deep learning can recover distance cues using robotic swarms and over-the-head wired headsets \cite{ref5,ref6}. However, these approaches rely on devices with larger acoustic apertures, six or more widely separated microphones all perfectly time synchronized, and operate on watt-level compute platforms with latencies exceeding 20 ms, characteristics incompatible with the strict power, size, and latency budgets of wireless hearables.

Achieving distance-selective auditory augmentation (Fig. 1A) on true wireless hearables therefore poses four fundamental challenges. First, the restricted microphone geometry of each ear severely limits spatial resolution (Fig. 1B). Unlike headsets that wire all microphones to a central processor, wireless hearables are physically separated; microphones on the left and right ears are not wired together. Second, many existing wireless hearable platforms \cite{ref7,ref8,ref9} lack instantaneous bidirectional streaming audio links between ears. Many wireless links would face a latency wall with wireless latencies up to 20–30 ms, far exceeding the sub-10 ms audio window required to maintain perceptually transparent end-to-end latency. As a result, by the time one ear receives microphone data from the other, the relevant audio chunk should have already been processed. Third, enabling distance-based spatial inference on low-power in-ear AI accelerators requires models that are both computationally efficient and robust to hardware-induced quantization noise. Fourth, the absence of datasets that account for the form-factor of wireless hearables, including inter-device delays, distance perception, and head-related transfer functions (HRTFs), makes it challenging to generalize to real-world users and environments.

Here we report the first system to overcome these barriers. Our key insight is to transform two independent earbuds into a cooperative, distributed microphone array, sharing raw microphone signals bidirectionally in real time, and designing a neural architecture that extracts distance cues from delayed and temporally stale information (Fig. 1C). This distributed approach effectively expands the spatial aperture while meeting aggressive constraints on latency, power, and form factor.

Specifically, we introduce (i) a binaural wireless hearable platform that achieves microsecond-level clock synchronization and real-time, bidirectional streaming of raw microphone data between devices; (ii) a delay-cooperative neural architecture that jointly processes local and temporally stale remote audio to recover robust distance cues despite wireless delays; (iii) a real-time implementation that runs on a low-power in-ear AI accelerator within the latency budget of hearing aids; and (iv) a clinical evaluation with 256 participants, including 42 with sensorineural hearing loss, showing 4–9 dB improvements in speech reception thresholds for co-directional talkers, with benefit that did not vary with degree of hearing loss.

\begin{figure}[tbp]
\centering
\includegraphics[width=\textwidth]{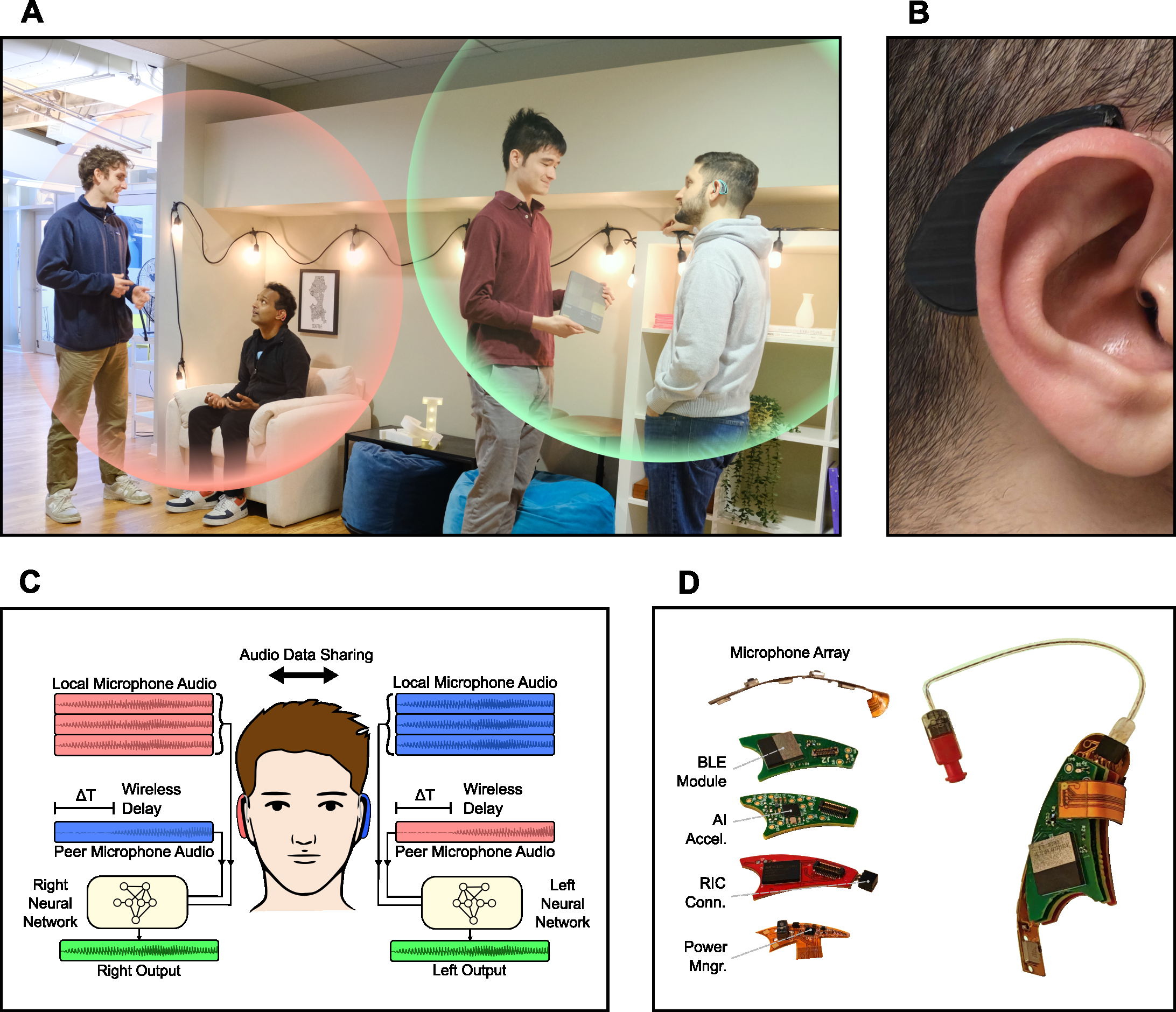}
\caption{\textbf{A} Participants wearing prototype hearing aids that selectively amplify nearby speech while suppressing distant voices and noise, even when interfering sounds originate from the same direction as the target speaker. \textbf{B} The behind-the-ear devices feature a receiver-in-canal (RIC) to amplify speech around the wearer. \textbf{C} Each device integrates three onboard microphones and one low-power AI accelerator, operating cooperatively to achieve distance-selective auditory augmentation in real time. A time-delay aware neural network on each device fuses local and remote microphone streams to extract speech with only a 10\,ms algorithmic latency. \textbf{D} An exploded view of the internal hearing aid circuitry showing the various components, alongside the fully assembled device.}
\label{fig1}
\end{figure}

\FloatBarrier
\section*{Results}

\FloatBarrier
\subsection*{Feasibility of distance-based perception on wireless hearables}

Prior work in signal processing \cite{ref10,ref11,ref12} and deep learning \cite{ref13,ref14,ref15,ref16} have explored extracting distance cues from audio signals. Achieving this on hearable devices however has had limited success. While prior work has explored deep learning for speech denoising on hearing aids \cite{ref7,ref17,ref18}, these approaches only suppress noise and cannot resolve co-directional speakers that differ only in distance, a configuration in which methods that discriminate sources by direction of arrival provide limited benefit \cite{ref19,ref20,ref21}. Recent commercial hearing aids have begun integrating on-device deep neural networks for spectral-temporal speech enhancement (e.g., Phonak’s DEEPSONIC accelerator, Oticon’s DNN 2.0, Starkey Edge AI), yet none has publicly demonstrated distance-based separation. Indeed, prior published work has not demonstrated distance-based acoustic augmentation on wireless hearables \cite{ref6}.

We therefore first analyze the problem under idealized conditions — all microphone signals instantaneously available across both devices, no computational constraints — to isolate the intrinsic limits of distance perception free from wireless latency, synchronization errors, or hardware limitations. Each device is assumed to carry three microphones (Fig. 1D). We also evaluate two inter-device sharing strategies that reflect practical bandwidth constraints: sharing one microphone channel per device, or sharing all three bidirectionally.

We evaluate a neural network on simulated data from six microphones distributed across both devices. Sharing all three channels enables distance-based acoustic augmentation at radii of 1, 1.5, and 2 m (Fig. 2A-C), with one target speaker within the radii and 1-2 interfering speakers. Models attenuate out-of-distance speakers by 70.49 dB in this idealized setting (Fig. 2D). Notably, reducing the number of shared microphone channels from three to one (Fig. 2E) does not substantially degrade signal-level metrics like the scale-invariant signal-to-distortion ratio (SI-SDR) \cite{ref22} or perceptual metrics (personalized DNSMOS OVRL \cite{ref23}, SCOREQ MOS \cite{ref24}). The models can also successfully separate the target speaker from an interfering speaker across a range of angular and radial distance differences between them (Fig. 2F).

Together, these results establish that inter-device information sharing can enable distance-based acoustic perception on wireless hearables, and that a single shared channel per device offers a favorable tradeoff between bandwidth and performance.

\begin{figure}[tbp]
\centering
\includegraphics[width=\textwidth]{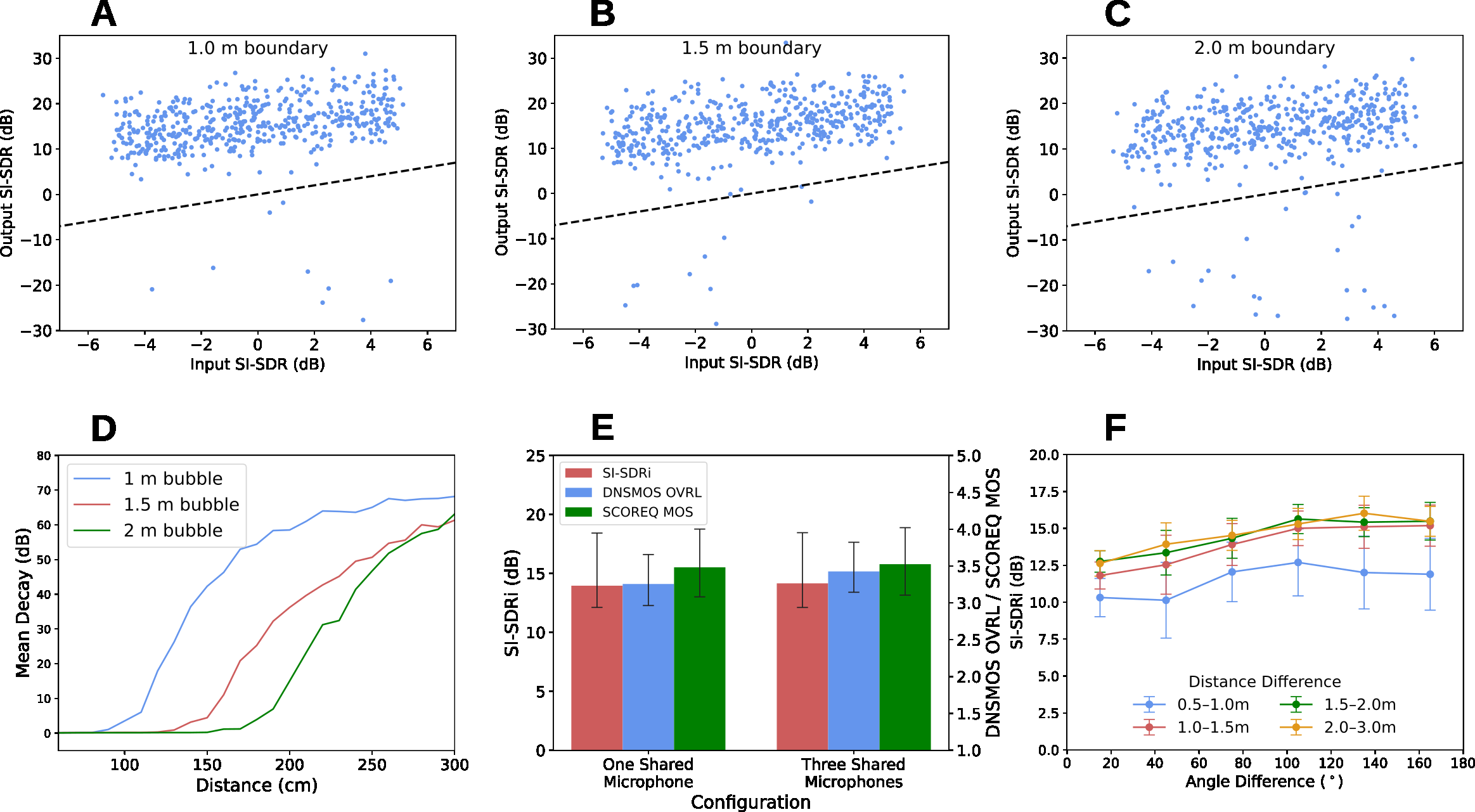}
\caption{\textbf{Simulated data evaluation.} \textbf{A--C} Scatterplot showing the network output SI-SDR as a function of the input SI-SDR for all samples in the simulated dataset with radii of 1\,m (\textbf{A}), 1.5\,m (\textbf{B}), and 2\,m (\textbf{C}). Samples above the dashed line see an improvement in the speech quality after being processed by the network. \textbf{D} Energy decay of a speech signal played at different distances from the hearing aids processed using different boundary sizes. \textbf{E} Mean SI-SDR improvement relative to the input signal (SI-SDRi), personalized DNSMOS, and SCOREQ MOS when 1 or 3 microphone channels are shared between the hearing aid devices. Each device has 3 local microphones, so the two configurations correspond to 4 and 6 total input channels per device respectively. \textbf{F} Mean SI-SDRi as a function of the absolute azimuthal difference between the inside and outside speakers relative to the wearer, where 0° is co-directional, shown for four ranges of radial distance difference. The error bars in \textbf{E} correspond to the inter-quartile range (IQR), while those in \textbf{F} correspond to the 95\% confidence interval (CI).}
\label{fig2}
\end{figure}

\FloatBarrier
\subsection*{Real-time delay-aware cooperative neural processing}

The above analysis assumes instant access to microphones on both devices and no computational constraints. In practice, our network must process audio in sub-10 ms chunks to meet latency requirements, yet wireless links like Bluetooth (BLE) introduce delays of up to 20–30 ms before peer microphone data arrives (Fig. 3A). The network must therefore perform distance perception using stale peer data that describes the recent past rather than the present moment. Resolving this fundamental tension, while remaining entirely on-device, is the central challenge we address next.

Since prior hearable platforms \cite{ref7,ref8,ref9} do not support bi-directional audio streaming between the binaural devices, we designed custom hardware and firmware pairing the GAP9 neural processor with a dedicated BLE module to enable continuous, low-latency inter-device audio streaming. Raw microphone audio is streamed in 6 ms packets at 16 kHz over a persistent BLE connection, with a jitter buffer on the receiving side that absorbs packet-to-packet arrival variation and fixes the peer audio delay to 36 ms. To ensure all microphone channels share a common clock, we implement a continuous synchronization protocol (see Methods) that keeps local and remote streams aligned to within one sample at 16 kHz, equivalently 62.5 µs (Fig. 3B).

Our cooperative neural networks take all four channels as input, including the peer microphone data with a 36 ms delay relative to the local channels. Rather than treating this delay as an error to be corrected, the networks are designed to operate with it, extracting distance information from the stale peer audio.

The network runs entirely on-device, processing each 6 ms audio chunk in 5.35 ms with an algorithmic latency of 10 ms. Fig. 3C shows the power consumption of different components on our wireless hardware, with the AI accelerator running our real-time model consuming the most power.

\begin{figure}[tbp]
\centering
\includegraphics[width=\textwidth]{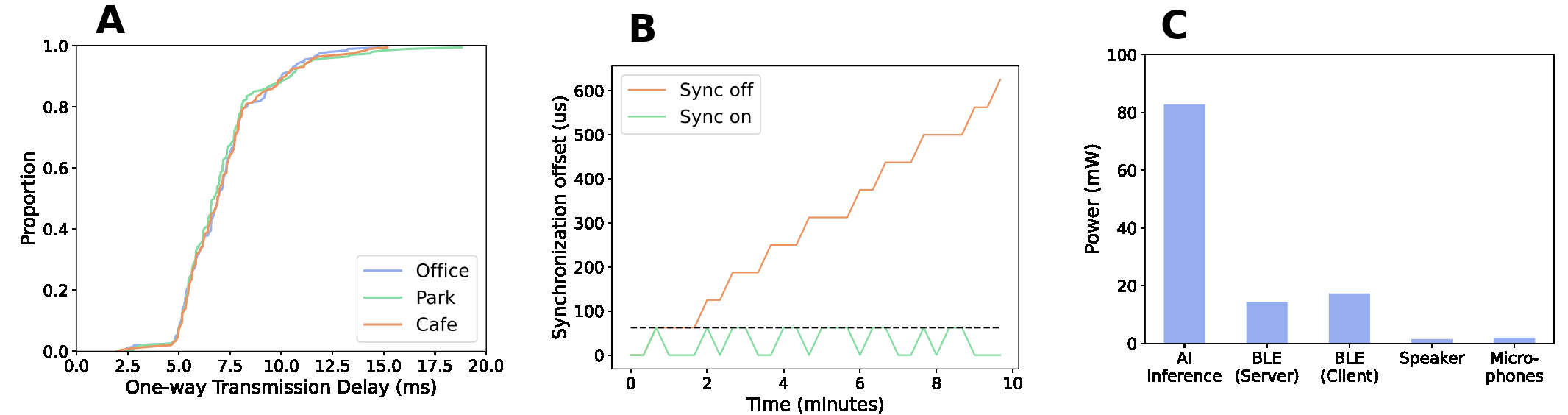}
\caption{\textbf{Wireless platform for real-time cooperative processing.} \textbf{A} CDF of wireless audio packet transmission delay across diverse indoor and outdoor environments. \textbf{B} Audio stream synchronization offset between devices over time, with and without the proposed multi-core synchronization algorithm. \textbf{C} Power consumption of key system components. ``Server and ``Client denote device roles used in the Bluetooth (BLE) synchronization protocol.}
\label{fig3}
\end{figure}

\FloatBarrier
\subsection*{Real-world generalization}

Models were trained on recordings captured with hearing-aid form-factor devices in a range of reverberant rooms. We evaluated on data from human participants wearing our hearing aids in reverberant scenarios in Figs. 4A-C, with neither participants nor environments seen during training or validation. Evaluation covers 0–2 target speakers within 1.5 m and 1–6 interfering speakers outside this distance.

Figure 4D shows the output energy decay relative to the input. These curves are computed from single-source recordings in our unseen test rooms: each recording of the loudspeaker at a given distance and angle is passed through the network on its own, with no other talkers, and the decay is the ratio of input energy at the topmost local microphone to the energy of the network output, in decibels. Each measurement is made at a fixed loudspeaker position; the horizontal axis aggregates across the distances and angles measured in each room. The models attenuate speakers outside 1.5 m by 22.02 dB on average while preserving speech within this distance.

Figure 4E shows output vs. input SI-SDR for one- and two-speaker scenarios. Approximately 91.7\% of test samples show positive SI-SDR improvements, with mean improvements of 8.12 dB and 6.15 dB for the one- and two-speaker cases, respectively. Figure 4F shows SI-SDRi with and without information sharing specifically in the occluded settings, i.e., when the target talker is 60-120 degrees from the hearing aid device and is partially or fully occluded by the human face. Inter-device information sharing provides a 5.44 dB improvement when the speaker is on the opposite side of the head (e.g., boosting left-network SI-SDR for right-side speakers).

Figure 4G shows that distance perception degrades as inter-device latency increases, yet even at 48 ms, information sharing still yields additional SI-SDRi over local-only processing in both one- and two-speaker scenarios. Figure 4H shows that increasing from one to three local microphones only improves SI-SDRi by 0.47 dB across both scenarios.

\begin{figure}[tbp]
\centering
\includegraphics[width=\textwidth]{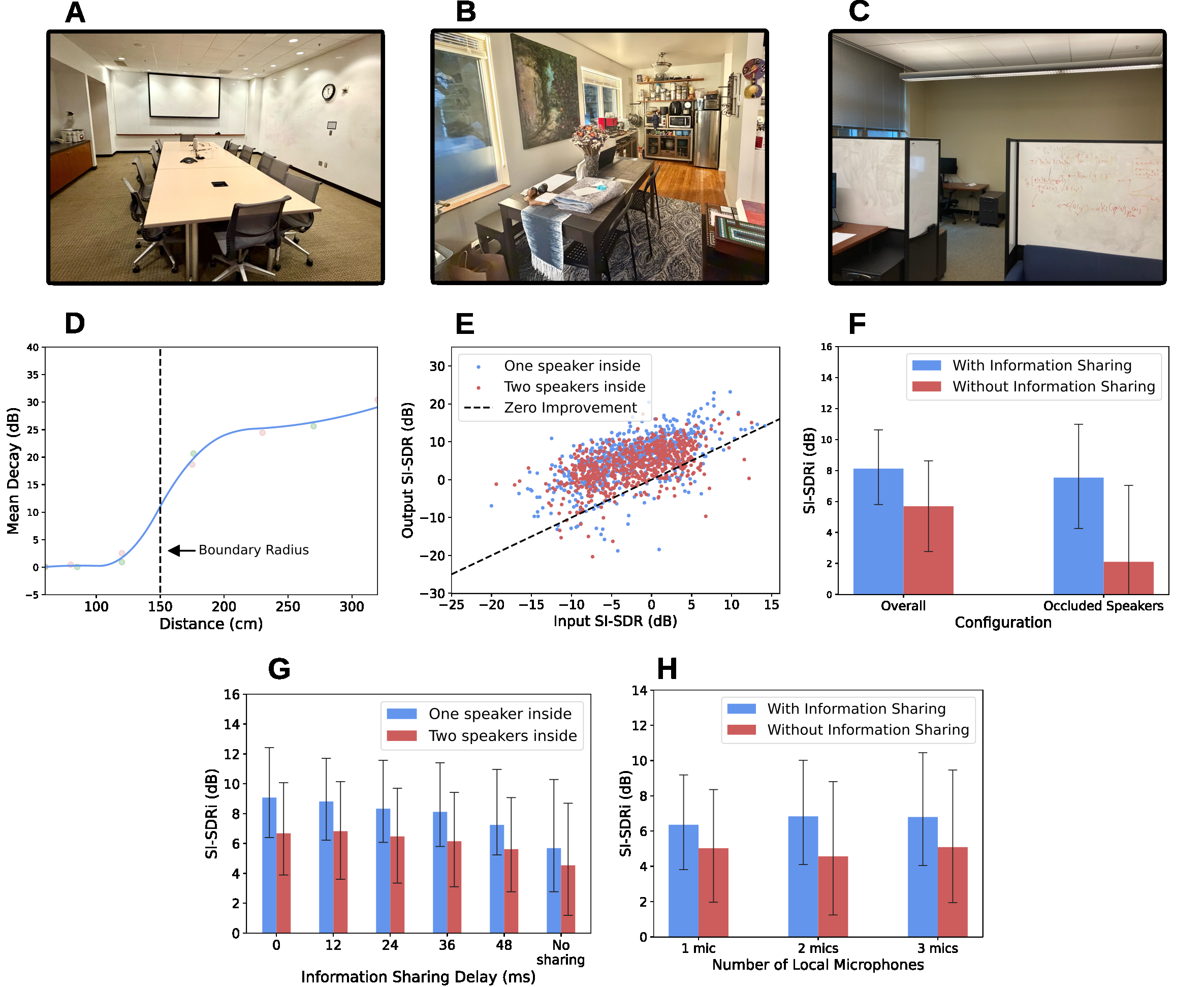}
\caption{\textbf{Real world evaluation with human participants.} \textbf{A--C} The unseen test environments used in our evaluations. \textbf{D} Energy decay of speech played at different distances from the participants. The solid curve is obtained by averaging results with quadratic interpolation; individual room measurements are overlaid. \textbf{E} Output SI-SDR as a function of the input SI-SDR for all samples in the test set. Red points denote one-speaker inside scenarios, blue points denote two-speaker scenarios. \textbf{F} Mean SI-SDRi for the one-speaker inside cases with and without information sharing shown across all speaker angles and then shown separately for occluded-speaker conditions. \textbf{G} Mean SI-SDRi for the one- and two-speaker scenarios versus information sharing delay, including the infinite-delay case (no information sharing). \textbf{H} Mean SI-SDRi for different choices of local microphone channels, with and without information sharing. With sharing, each configuration receives one additional channel from the remote device, for 2, 3, or 4 total input channels. All error bars represent the IQR of the corresponding variables across the relevant data.}
\label{fig4}
\end{figure}

\FloatBarrier
\subsection*{Human perception studies}

We analysed data from 256 participants across four cohorts: 214 normal-hearing listeners tested online (ages 18–60) and 42 listeners with documented bilateral sensorineural hearing loss tested in-person (ages 38–98, mean better-ear pure tone average (PTA) 32.7 ± 14.2 dB HL) (audiograms in Extended Data Fig. 1).PTA is the mean pure tone threshold at 500, 1000, and 2000 Hz in dB hearing level (0 dB HL is the audiometric reference level and higher values indicate poorer hearing, with thresholds up to 25 dB HL conventionally considered within normal limits); better-ear PTA uses the ear with the lower threshold.

All participants listened to recordings captured on our hearing aid hardware worn by a human listener, with target speech at 70 cm and interferers at 250 cm, along the same azimuth and elevation. Speech intelligibility was assessed via Speech Reception Thresholds (SRTs), the signal-to-noise ratio at which a listener correctly identifies 70.7\% of the speech material, determined by an adaptive 2-down-1-up procedure that decreases the signal-to-noise ratio after two consecutive correct responses and increases it after an incorrect response (see Supplementary Material). Lower SRTs indicate better intelligibility, so a difference in SRT is the change in signal-to-noise ratio a listener needs to achieve the same understanding.

We evaluated two models: a tiny model that runs real-time on GAP9, and a large model with roughly 7× more parameters that exceeds GAP9’s hardware budgets but represents near-future hearable platforms, together bracketing perceptual benefit achievable today and in the near term. Normal-hearing group 1 (n = 102) compared the unprocessed mixture with both models. Normal-hearing group 2 (n = 112) compared the unprocessed mixture with the tiny model and with MossFormer2, a speech enhancement baseline. Both groups were tested in two masking conditions (multi-talker babble plus one Coordinate Response Measure (CRM) speaker \cite{ref25}; two concurrent CRM speakers). Hearing-loss group 1 (n = 20) completed the babble plus one CRM speaker condition with the unprocessed mixture and the large model, establishing an upper bound on benefit. Hearing-loss group 2 (n = 22) completed the same condition with the unprocessed mixture and the tiny model, with each participant’s own NAL-RP prescription applied to both conditions, and additionally rated listening effort, sound quality, and preference. While the above evaluations varied the target and interferer locations and angles, all speakers in the human perception studies were co-directional (i.e., at the same azimuth and elevation), specifically targeting the configuration in which methods relying on angular separation provide the least benefit.

\noindent \textbf{Normal-Hearing Group 1.} In the multi-talker babble masking condition (n = 51), the mean SRT values were -3.95 dB (SD = 1.85) for the mixture, -8.31 dB (SD = 1.57) for the tiny model and -11.96 dB (SD = 2.66) for the large model (Fig. 5A). A repeated-measures ANOVA revealed a significant main effect of processing condition on Speech Reception Thresholds (SRT), F(2,100) = 326.32, p < .001, $\eta^2_p$ = 0.867. Post-hoc pairwise comparisons with Bonferroni correction showed that between the mixture and the large model the mean SRT improvement was 8.01 dB (95\% CI: [7.44, 8.57], t(50) = 27.72, p < .001, $d_z$ = 3.88) while the improvement between the mixture and the tiny model was 4.36 dB (95\% CI: [3.76, 4.96], t(50) = 14.23, p < .001, $d_z$ = 1.99). Both models significantly outperformed the unprocessed mixture, with the large model providing an additional 3.65 dB (95\% CI: [2.97, 4.32], t(50) = 10.61, p < .001, $d_z$ = 1.49) advantage over the tiny model.

As shown in Fig. 5B, in the two-CRM-speaker masking condition (n = 51), the mean SRT values were: mixture -0.13 dB (SD = 2.27), tiny model -5.41 dB (SD = 2.11), large model -7.27 dB (SD = 1.85). A repeated-measures ANOVA revealed a significant main effect of processing condition on SRT, F(2,100) = 353.04, p < .001, $\eta^2_p$ = 0.876. The two-concurrent talker condition proved substantially more challenging overall, with the mixture SRTs approximately 3.82 dB higher than in the babble plus single interfering speaker condition. Despite the increased difficulty, both models provided significant improvements over the unprocessed mixture, with a mean SRT improvement of 7.14 dB (95\% CI: [6.60, 7.68], t(50) = 26.11, p < .001, $d_z$ = 3.66) for the large model and 5.28 dB (95\% CI: [4.72, 5.84], t(50) = 18.59, p < .001, $d_z$ = 2.60) for the tiny model. The SRT improvement in both masker conditions is shown in Fig. 5C. The advantage of large model over tiny model was smaller at 1.86 dB (95\% CI: [1.31, 2.41], t(50) = 6.67, p < .001, $d_z$ = 0.93) compared to the babble plus one interfering speaker condition.

Notably, while the two-CRM-speaker masking condition was more challenging than babble masking (baseline difference of 3.82 dB), the tiny model demonstrated greater benefit in this harder condition (5.28 dB improvement vs. 4.36 dB in babble), suggesting the neural networks may be particularly effective for competing talker scenarios. The large model maintained consistent benefit across both masking types (7.14-8.01 dB improvement).

\begin{figure}[tbp]
\centering
\includegraphics[width=\textwidth]{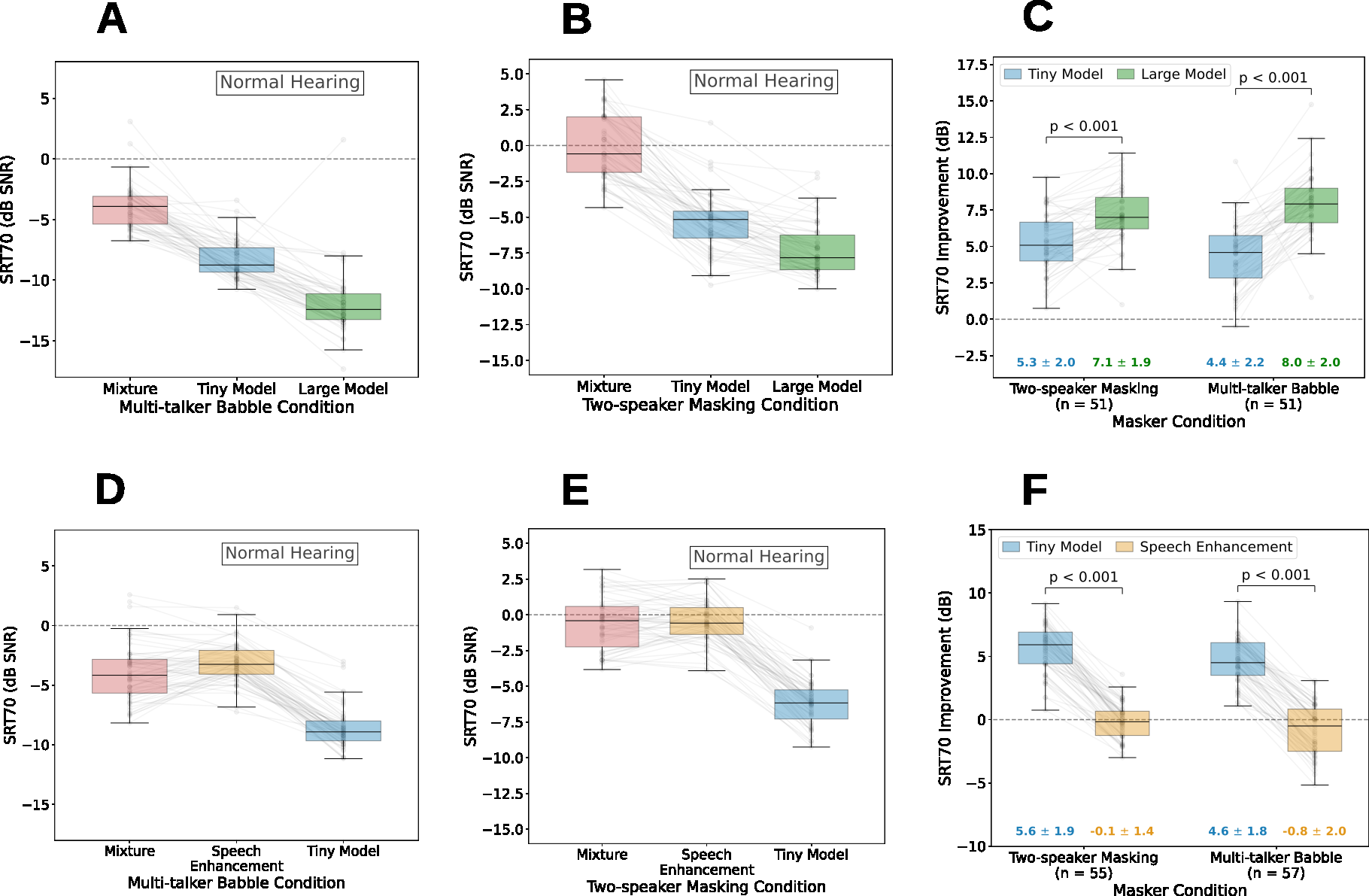}
\caption{\textbf{A} SRT (dB SNR) for normal-hearing participants ($n = 51$) in the multi-talker babble masking condition across three processing states: unprocessed mixture, tiny (real-time) model, and large model. Individual participant trajectories shown as gray lines. \textbf{B} Same as \textbf{A} for the two-CRM-speaker masking condition ($n = 51$). \textbf{C} SRT improvement over the unprocessed mixture for the tiny and large models in both masking conditions. \textbf{D} SRT (dB SNR) for a second normal-hearing cohort ($n = 57$) in the multi-talker babble masking condition across three processing states: unprocessed mixture, tiny model, and MossFormer2~\cite{ref26}, a non-causal speech enhancement baseline. \textbf{E} Same as \textbf{D} for the two-CRM-speaker masking condition ($n = 55$). \textbf{F} SRT improvement over the unprocessed mixture for the tiny model and MossFormer2 in both masking conditions. SRT: speech reception threshold at 70.7\% correct.}
\label{fig5}
\end{figure}

\noindent \textbf{Normal-Hearing Group 2.} To test whether the benefit depends on distance-based processing specifically, rather than on speech enhancement in general, a second online cohort compared the tiny model against MossFormer2, a generic speech enhancement baseline. In the multi-talker babble masking condition (n = 57), the mean SRT values were -3.98 dB (SD = 2.42) for the mixture, -8.55 dB (SD = 1.81) for the tiny model, and -3.17 dB (SD = 1.65) for MossFormer2 (Fig. 5D). A repeated-measures ANOVA revealed a significant main effect of processing condition on SRT, F(1.79, 100.40) = 313.21, p < .001, $\eta^2_p$ = 0.848. Post-hoc pairwise comparisons with Bonferroni correction showed that the tiny model improved the SRT by 4.57 dB relative to the mixture (95\% CI: [4.10, 5.04], t(56) = 19.37, p < .001, $d_z$ = 2.57), with all 57 participants improving. MossFormer2 did not improve the SRT relative to the unprocessed mixture, and produced a small decrement of 0.80 dB (95\% CI: [-1.33, -0.28], t(56) = -3.07, p = .010, $d_z$ = -0.41), with 23 participants improving, 31 performing worse, and 3 unchanged. The tiny model improved the SRT by 5.37 dB relative to MossFormer2 (95\% CI: [4.99, 5.76], t(56) = 27.96, p < .001, $d_z$ = 3.70).

As shown in Fig. 5E, in the two-CRM-speaker masking condition (n = 55), the mean SRT values were: mixture -0.60 dB (SD = 1.87), tiny model -6.21 dB (SD = 1.60), MossFormer2 -0.48 dB (SD = 1.52). A repeated-measures ANOVA again revealed a significant main effect of processing condition on SRT, F(1.78, 96.31) = 442.45, p < .001, $\eta^2_p$ = 0.891. The tiny model improved the SRT by 5.60 dB relative to the mixture (95\% CI: [5.09, 6.12], t(54) = 21.99, p < .001, $d_z$ = 2.97), with all 55 participants improving, and by 5.73 dB relative to MossFormer2 (95\% CI: [5.31, 6.15], t(54) = 27.63, p < .001, $d_z$ = 3.73) (Fig. 5E). MossFormer2 did not differ from the unprocessed mixture (-0.13 dB, 95\% CI: [-0.51, 0.26], t(54) = -0.65, p = 1.00). A generic speech enhancement model therefore provided no intelligibility benefit in either masking condition, while distance-based processing lowered thresholds for every participant tested. Intuitively, a speech enhancer improves the quality of the loudest speaker, and with multiple talkers at negative SNRs in both conditions, it has limited information for identifying and suppressing only the interferers.

\noindent \textbf{Hearing Loss Group 1.} This group completed the babble masking condition and were tested only with the large model to assess maximum potential benefit. As shown in Fig. 6A the mean SRT values were: Mixture 0.15 dB (SD = 3.29) and large model -8.58 dB (SD = 4.07). A paired t-test revealed highly significant improvement from distance-based augmentation, where the mean SRT improvement was 8.74 dB (95\% CI: [7.33, 10.15], t(19) = 13.20, p < .001, $d_z$ = 2.95). Figure 6C shows that the magnitude of benefit in the hearing loss group (8.74 dB) was similar to that observed in the normal-hearing babble group (8.01 dB); a Welch’s t-test confirmed no significant difference between groups (t(26.6) = -1.01, p = 0.32).

Finally, we examined whether degree of hearing loss moderated the benefit from our networks by computing the correlation between SRT improvement and better-ear PTA as well as better-ear word recognition score. The correlation was weak and non-significant for both (Pearson r = 0.035, p = .885 for PTA and Pearson r =-0.078, p = .744 for word recognition score), consistent with benefit not varying across the range of hearing loss severity tested, from near-normal hearing through moderately severe loss.

To directly compare subgroups, we split the hearing loss participants by better-ear PTA: eight participants with speech-frequency thresholds in the normal range ($\leq$25 dB HL) showed a mean improvement of 8.79 ± 2.90 dB, while twelve participants with elevated thresholds showed 8.70 ± 3.13 dB. The difference was negligible (Mann–Whitney U = 49.5, p = 0.94, rank-biserial r = −0.03; 95\% CI of difference [−2.67, 2.38] dB), consistent with distance-based augmentation benefit not varying with degree of hearing loss in this sample.

\noindent \textbf{Hearing Loss Group 2.} A second hearing loss cohort was tested with the deployable tiny model rather than the large model, with each participant’s own NAL-RP prescription applied to both the unprocessed mixture and the model output, so that any difference between conditions reflects the algorithm rather than audibility. As shown in Fig. 6B, the mean SRT values were 0.65 dB (SD = 3.97) for the mixture and -4.44 dB (SD = 3.02) for the tiny model. The mean SRT improvement was 5.09 dB (95\% CI: [3.67, 6.51], t(21) = 7.45, p < .001, $d_z$ = 1.59; Wilcoxon signed-rank p < .001), with 20 of 22 participants improving. As in group 1, benefit did not vary with degree of hearing loss (Pearson r = 0.093, p = .68 against better-ear PTA).

This group also rated listening effort, sound quality, and preference at two fixed signal-to-noise ratios. Listening effort was lower with the tiny model at both levels (5.95 versus 3.61 at −1 dB and 4.78 versus 3.08 at +2 dB, both p < .001; Fig. 6D), and sound quality was rated higher rather than lower (3.49 versus 4.08 and 3.78 versus 4.24, both p = .001; Fig. 6E), indicating no perceptible artifact penalty. The tiny model was chosen on 79 of 88 preference trials, and 19 of 22 participants preferred it on a majority of their trials with the remaining three expressing no preference and none preferring the mixture (sign test, p < .001; Fig. 6F).

\begin{figure}[tbp]
\centering
\includegraphics[width=\textwidth]{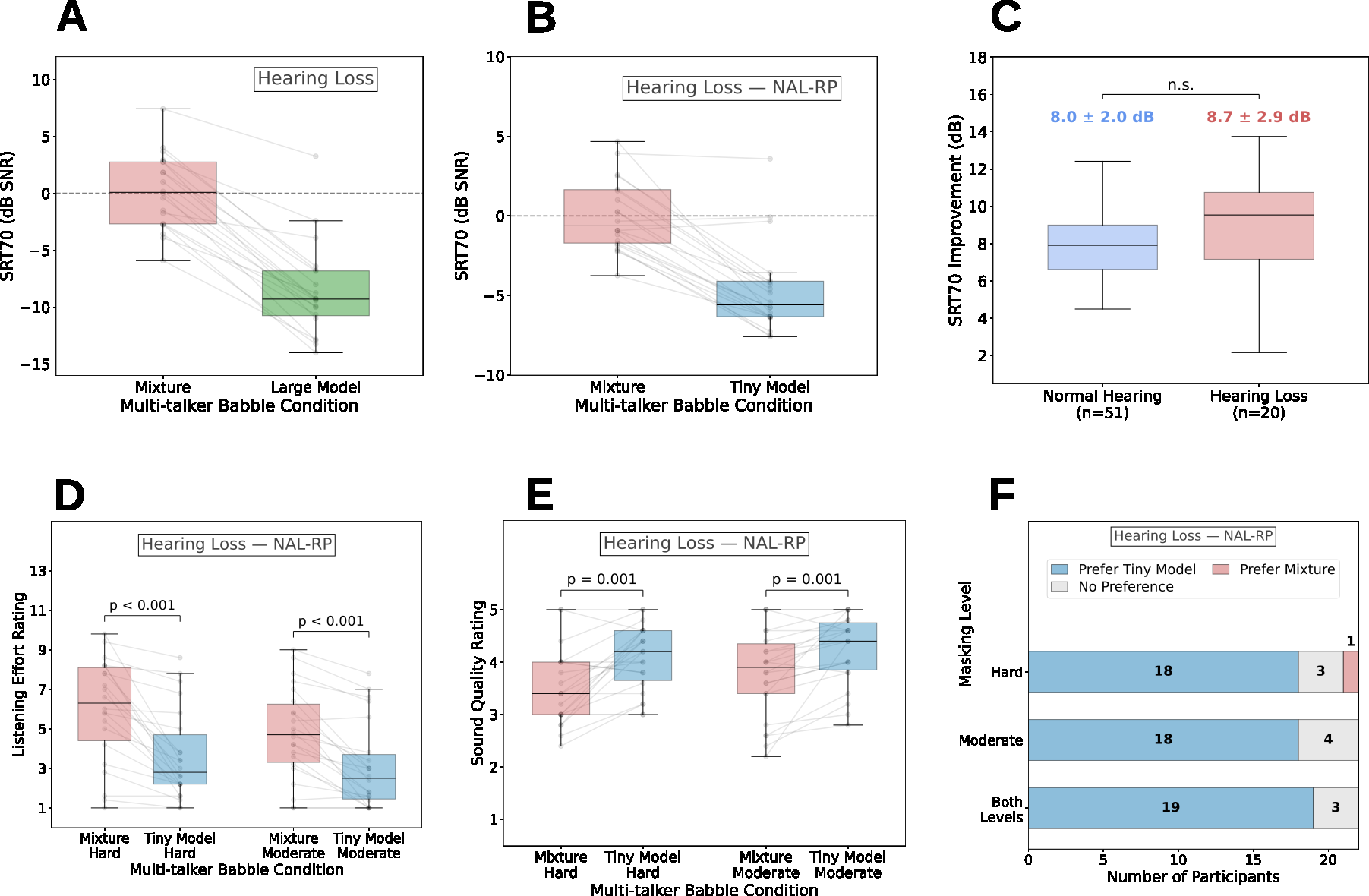}
\caption{\textbf{A} SRT for hearing loss participants ($n = 20$) in the babble masking condition, comparing unprocessed mixture and large model. \textbf{B} Same as \textbf{A} for a second hearing loss cohort ($n = 22$), comparing unprocessed mixture and tiny model. In this cohort both conditions were amplified with each participant\textquoteright s own NAL-RP prescription, a frequency-dependent gain derived from their audiogram to restore audibility, so that any difference between conditions reflects the algorithm rather than audibility. \textbf{C} Mean SRT improvement for the large model in normal-hearing (babble condition, $n = 51$) and hearing loss ($n = 20$) groups; error bars denote $\pm$1 SD; n.s., not significant (Welch\textquoteright s $t$-test, $p = 0.32$). \textbf{D} Listening effort ratings for the unprocessed mixture and the tiny model output at two fixed SNRs (+2 and $-1$\,dB), on a 13-point scale from 1 (no effort) to 13 (extreme effort); each participant rated five utterances per condition at each SNR. \textbf{E} Quality and naturalness ratings on a 5-point scale from 1 (bad) to 5 (excellent) for the same presentations as \textbf{D}. \textbf{F} Two-alternative forced-choice preference between the unprocessed mixture and the tiny model output, four trials per participant with two at each SNR.}
\label{fig6}
\end{figure}

\FloatBarrier
\section*{Discussion}

We demonstrated the first real-time, distance-based speech enhancement on fully wireless hearables using cooperative on-device deep learning. In speech reception threshold testing with 256 participants, including 42 with sensorineural hearing loss, the system improved intelligibility by 4.4–8.7 dB for co-directional talkers, and the benefit did not vary with degree of hearing loss.

Distance-based speech enhancement suits scenarios where conversational partners are consistently closer than interfering sources: restaurants, receptions, conference rooms, and open offices. It is least appropriate when the desired speaker is far while unwanted sources are near, e.g., a lecture where neighbors chat nearby, or a driver trying to hear a back-seat passenger. Such cases require a different selection criterion, such as direction or speaker identity, as explored in prior work \cite{ref27,ref28}.

We target Bluetooth because it is widely deployed beyond hearing aids to earbuds and other hearables, but the method does not depend on it: performance improves monotonically as transmission delay decreases, so lower-latency links such as near-field magnetic induction (NFMI) would only strengthen the bubble capability. Contemporary ear-to-ear NFMI links are digital and time-division duplexed, with latency set by frame period, buffering, and retransmission budget, and raw rates of a few hundred kbps before overhead. As transmission delay falls, buffering between the radio and compute subsystems comes to dominate the end-to-end budget, so delay-aware training remains valuable even over low-latency links.

Although our training data contains no wearer speech, the system preserves own speech, likely because the wearer’s mouth lies well within the target distance and exhibits the near-source cues present at the closest training positions. This behavior is emergent rather than designed; dedicated own-speech data is needed to characterize it across wearers and vocal effort, and to support applications where the wearer wants their own voice attenuated. Behavior at the boundary is likewise not explicitly supervised. Reducing boundary flicker is an open direction, both technically, through temporal hysteresis or explicit supervision near the boundary, and perceptually, since a sharper boundary trades off against responsiveness to talkers who genuinely move. Motion is a third case the model was not trained for: our datasets contain only stationary sources, yet the system tracks talkers who walk across the boundary, with a small lag in picking them up or dropping them (Supplementary Fig. 3). Targeted training data containing sources that cross the boundary mid-utterance would likely reduce this lag considerably.

With two CP1254 cells (580 mWh) and a measured system draw of roughly 100 mW dominated by the AI accelerator, our prototype runs for about 5 hours of continuous operation at 85\% buck converter efficiency. Effective battery life is considerably longer in practice, since the accelerator need only run when the AI mode is active; a design that activates it on detected background noise would duty-cycle the model and substantially reduce average energy consumption, with the gain depending on how often the wearer encounters noise and on a user-dependent threshold. We observed no perceptible heating when running the device continuously until the battery was depleted, so thermal dissipation was not a limiting factor at this power level, though a smaller enclosure or a higher-power accelerator could change this.

All target and interfering speakers in our perceptual evaluation were co-directional, differing only in distance. This targets the condition in which existing spatial processing technologies provide no benefit \cite{ref19,ref20,ref21,ref29}: directional microphone benefit reaches zero at zero angular separation \cite{ref30,ref31}, and empirical tests of adaptive differential microphones and minimum variance distortionless response beamformers confirm no benefit when target and interfering speech are colocated \cite{ref32}, despite the same algorithms yielding 5–7 dB improvement with angular separation. On the other hand, a beamformer built from position-dependent transfer functions could in principle distinguish co-aligned sources at different radii, which is the inference our system performs implicitly from the mixture itself. To our knowledge, no published study reports SRT improvement from any spatial processing strategy when speech and masker share a direction. Recent commercial hearing aids using deep neural networks (Phonak DEEPSONIC, Oticon DNN, Starkey Edge AI) can exploit learned spectral patterns and differences between speech and non-speech sources, but no published evaluation has demonstrated improvement for co-directional speech and masker, and spectral-temporal methods cannot distinguish speakers of similar vocal characteristics at different distances. The 4–9 dB improvements we report in the clinical study therefore occur in a condition intractable for prior spatial processing methods and complementary to spectral-temporal enhancement. In principle, the two could operate concurrently: directional processing suppresses off-axis interference while distance-based processing resolves co-directional sources.

Every comparison of our models against the unprocessed mixture produced a large within-subjects effect (Cohen’s $d_z$ = 1.6–3.9, computed as $t/\sqrt{n}$ from paired differences), with mean improvements of 4.36 to 8.74 dB. Improvements of this scale have otherwise been reported mainly for remote microphone systems \cite{ref33} and offline deep-learning-based speech enhancement \cite{ref34}, neither of which operates in a wireless, on-device, distance-aware form factor.

In our exploratory analysis, the correlation between better-ear pure-tone average and SRT improvement was negligible (Pearson r = 0.035, p = .885), and the hearing loss group showed equivalent benefit to normal-hearing participants tested under the same conditions (8.74 vs. 8.01 dB, p = 0.32). Though the hearing loss sample (n = 20) was underpowered to detect moderate correlations, this pattern is consistent with the mechanism: distance-based augmentation improves the signal-to-noise ratio of the acoustic input before it reaches the auditory system, rather than compensating for peripheral deficits. This is different from amplification, which addresses reduced audibility, and suggests that distance-based augmentation and conventional hearing aid processing address complementary aspects of communication difficulty in noise. Eight of the twenty hearing loss participants had speech-frequency thresholds in the normal range but elevated high-frequency thresholds, yet showed benefit comparable to those with moderate loss. This is consistent with reports of clinically significant noise difficulty in individuals with normal audiograms \cite{ref35,ref36}, linked to cochlear synaptopathy \cite{ref37,ref38}, for whom improved signal-to-noise ratio rather than audibility is the primary need.

The co-directional test condition is also common in practice. Situations with noise behind the listener and speech in front, account for approximately one-third of active listening time \cite{ref39}, while multi-talker environments with noise from multiple directions are exceedingly common in everyday communication \cite{ref40}. Within such environments, co-directional configurations arise frequently: at a restaurant table, speakers at 1 m and 3 m may subtend negligible angular separation from the listener, and older hearing-impaired listeners showed no significant spatial release from masking at separations smaller than 30 degrees \cite{ref41}, making many practical configurations functionally co-directional. Human auditory distance perception offers no alternative: perceived distance follows a compressive power function with an exponent of approximately 0.54 and large trial-to-trial variability \cite{ref3}, and distance is absent from the recognised primitive grouping cues for auditory stream segregation \cite{ref42}.

Our cooperative architecture constitutes a general platform beyond distance-based processing. Prior work demonstrated target speech \cite{ref28} and semantic hearing \cite{ref43} on wired or smartphone-tethered devices; the fully wireless platform shown here could bring these capabilities to self-contained hearables. Further extensions include neuro-steered hearing aids using the array’s source separation as input to auditory attention decoding \cite{ref44}, and a pre-processed front end for cochlear implant users providing distance-based separation without modification to existing sound processors. Prescribed frequency-shaping from audiological fitting can be applied directly to the neural network output, ensuring compatibility with standard hearing aid workflows, and because all processing occurs on-device, the approach avoids privacy concerns associated with cloud processing.

Our perception studies have the following limitations. The perceptual evaluation presented prerecorded stimuli captured by our device worn by a human listener in a real acoustic environment with loudspeakers at target and interferer distances. Live evaluation in diverse acoustic scenes was not in the scope of our evaluation. Additionally, presentation level was not controlled across remote participants, though the adaptive SRT procedure makes the outcome measure robust to absolute level differences. The study did not assess real-world usage patterns or how users adapt over time to distance-based speech enhancement. The hearing loss sample was relatively modest (n=42) and drawn from a single clinical site, and all data used English-language speech, thus our results should be seen as early evidence of feasibility.

From a technological standpoint, our prototype uses the GAP9 AI accelerator, though alternatives such as the Analog Devices MAX78000/78002, Arm Ethos-U55/U85, and Kendryte K210/K230/K510 are emerging; evaluating them is an important direction. Our power figures assume continuous operation, but duty-cycling the accelerator upon noise detection could substantially reduce average energy. Results also show that performance scales with model size, while reducing microphone count remains viable when inter-device sharing is maintained, suggesting smaller devices that trade microphones for on-device compute.

Active noise cancelation (ANC) on earbuds and headphones must run with sub-millisecond latency, but need not contend with our models: it runs on dedicated DSP hardware, separate from the AI accelerator, and many current chips provide both. For example, GAP9’s Smart Filter Unit computes filters with sample-level latency independently of the compute cluster running our networks. ANC also does not contend for the radio: its path is entirely local, using each device’s microphones and speaker without peer data, leaving the wireless link to carry only the shared microphone channel as in our prototype. Our approach is platform-agnostic and should generalize to consumer wireless earbuds, broadening access to distance-based augmentation.

\FloatBarrier
\section*{Methods}

\FloatBarrier
\subsection*{Evaluation data}

Simulated scenes (Fig. 2) place a hearing-aid wearer in randomly generated reverberant rooms with 0–2 talkers inside and 1–2 interfering sources outside the target distance. Real-world evaluation (Fig. 4) uses recordings from participants wearing the prototype in rooms and on wearers not used for training, with 0–2 talkers inside 1.5 m and 1–6 interfering sources outside it.

\FloatBarrier
\subsection*{Hardware design}

Our prototype devices build on our NeuralAids platform \cite{ref7}, which we extend with cross-device audio streaming and clock synchronization, capabilities not demonstrated in \cite{ref7} but essential to our design.

\subsubsection*{Time synchronization and drift compensation}

Our BLE module (Nordic nRF5340 ISP2053) drives all audio clocks. We chose this module for two reasons: its dedicated clock operates at a 12.288 MHz base frequency, cleanly generating standard audio clocks such as 3.072 MHz; and its dual-core architecture with network and application cores, ensures time-critical BLE and audio operations run without competing for resources.

The primary device acts as time sync server, broadcasting its local clock tick count every 20 ms; the secondary device acts as a client and compares this against its own ticks to estimate drift. When drift exceeds one sample at 16 kHz, the BLE module inserts or removes a sample to keep the remote and local audio streams aligned on the GAP9. The secondary also piggybacks its estimated drift onto outgoing audio packet metadata, allowing the primary to apply the corresponding correction to its own remote stream. Each device maintains a timer T1 running at 16 MHz, which overflows every 200 ms and increments a secondary timer T2. A reference timestamp (in 16 MHz ticks) is calculated using T1 and T2. A third timer schedules Timeslot events for radio access: on the server, these events are used to transmit packets containing T1 and T2 to the clients; on the client, they power the radio to receive them. The client adjusts its own T1 and T2 to match the server.

The multi-core nRF5340 introduces three challenges absent in prior single-core Nordic implementations \cite{ref5,ref8}: radio hardware access (required for time sync) is restricted to the network core; audio clocks are only accessible from the application core; and computing clock drift requires comparing ticks from both cores with minimal latency. We address these by splitting the algorithm across cores. On the client, when a time sync packet arrives, the network core writes the server tick count to shared memory and immediately triggers an interrupt on the application core, which records its local audio ticks, reads the server ticks from shared memory, and computes the drift. This drift determines when to insert or remove a sample to keep local and peer streams aligned. To start the audio clocks simultaneously on both devices, we use Nordic’s programmable peripheral interrupt (PPI) feature to trigger application core callbacks whenever T1 overflows, i.e. at 200 ms intervals, without preempting the network core. After connecting over BLE, the devices negotiate a specific interval at which both arm a PPI to start the I2S clock, then disarm it at the following interval to prevent repeated starts.

\subsubsection*{Audio information sharing and processing}

On startup, the devices establish a BLE connection to share data (see Supplementary Material). The GAP9 receives audio from four sources: three local PDM microphones and one bidirectional I2S channel from the BLE module used to stream audio to and from the peer. A separate I2S interface drives the speaker. All audio clocks are sourced from a single clock line from the bidirectional I2S interface to the BLE module. To do this, the I2S interface is configured to transfer 48 kHz 32-bit stereo audio frames, which results in a 3.072 MHz bit clock. Additionally, the interface is used to transfer several information streams between the GAP9 and the BLE Module. From the perspective of the BLE Module, the left channel of the incoming audio is dedicated to the most recent recorded audio to be shared with the peer device, while recorded audio on the GAP9 is transferred over the right channel for downloading purposes. Outgoing audio streams are similarly divided, with the left channel used to transfer received audio from the peer device to the GAP9, while the right channel is used to transfer external audio for playback, e.g. to stream audio from a smartphone. All audio transferred via the I2S interface is formatted as 16-bit PCM at 16 kHz. To make it compatible with the I2S interface sample rate and bitrate, the transmitter and receiver utilize the upper 16 bits of every third sample.

Every 1 ms, an I2S callback on the BLE module transfers audio to and from the GAP9. Audio is buffered into 6 ms packets, each carrying a sequence number, and delivered to the peer via BLE notifications. On receipt, the sequence number is compared against the expected value: in-order packets are written directly to an outgoing ring buffer; detected gaps cause the corresponding number of zero samples to be inserted. To handle large gaps without ring buffer overflow, a dedicated zero counter tracks how many silence samples to emit before resuming buffered audio. If the I2S callback fires before the expected packet has arrived, the slot is marked late, filled with zeros, and the expected sequence number is advanced; any packet arriving late for that slot is discarded. A fixed pre-fill of silence at initialization establishes a deterministic latency, ensuring callbacks always have sufficient time to arrive before being marked late.

\FloatBarrier
\clearpage
\FloatBarrier

\clearpage

\begin{figure}[h]
\centering
\includegraphics[width=0.6\textwidth]{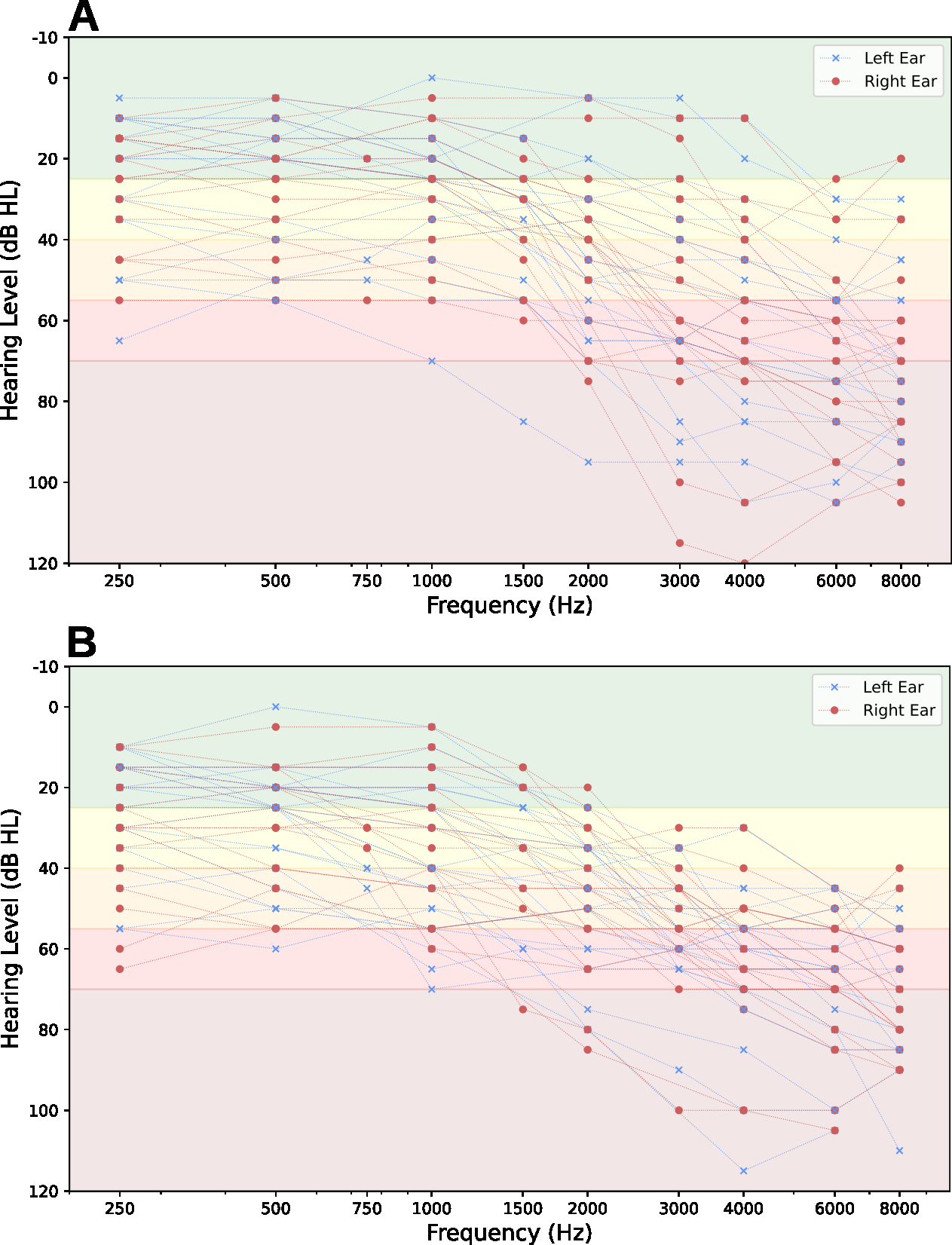}
\caption*{\textbf{Extended Data Figure 1:} Audiometric profiles of hearing loss participants in (a) the first cohort ($n = 20$) and (b) the second cohort ($n = 22$). Pure-tone air-conduction thresholds plotted in standard audiogram format (lower values indicate better hearing). Red circles, right ear; blue crosses, left ear. Shaded regions indicate hearing loss severity categories: normal ($\leq$25\,dB HL), mild (26--40\,dB HL), moderate (41--55\,dB HL), moderately severe (56--70\,dB HL), severe (71--90\,dB HL), and profound ($>$90\,dB HL). In the first cohort, configurations were predominantly sloping (17 of 20 participants), with mean thresholds rising from 26\,dB HL at 500\,Hz to 68\,dB HL at 8000\,Hz, and better-ear PTA ranged from 6.7 to 56.7\,dB HL (mean = 29.6 $\pm$ 13.9). In the second cohort, configurations were likewise predominantly sloping (21 of 22 participants), with mean thresholds rising from 29\,dB HL at 500\,Hz to 70\,dB HL at 8000\,Hz, and better-ear PTA ranged from 11.7 to 61.7\,dB HL (mean = 35.5 $\pm$ 14.1). PTA: pure-tone average (500, 1000, 2000\,Hz).}
\end{figure}

\begin{figure}[h]
\centering
\includegraphics[width=\textwidth]{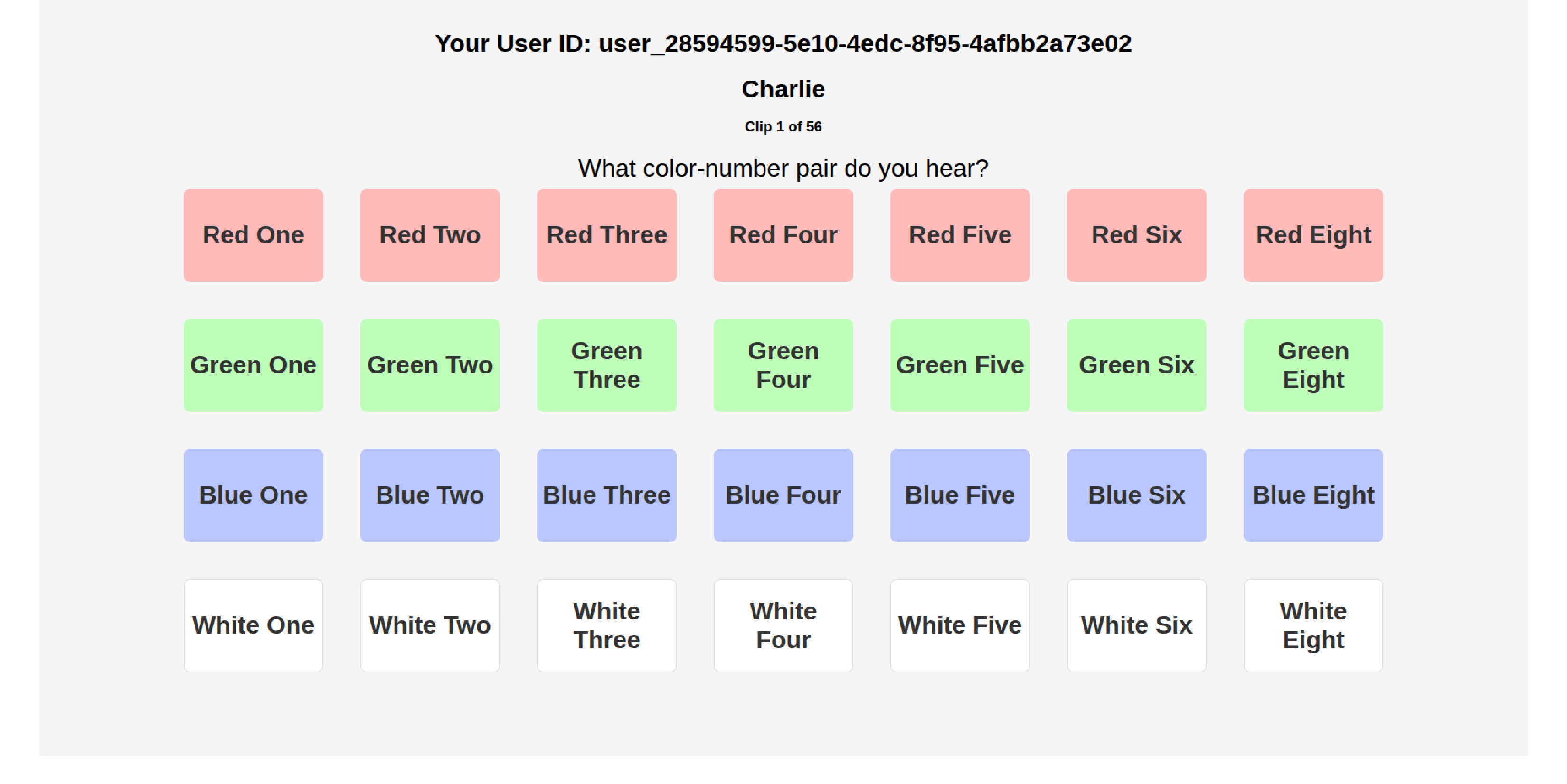}
\caption*{\textbf{Extended Data Figure 2:} Coordinate Response Measure (CRM) task interface used in the perceptual evaluation. Participants selected the color--number combination spoken by the target talker from a 4 $\times$ 7 grid. Each trial presented one CRM sentence, and the adaptive procedure adjusted the signal-to-noise ratio based on response accuracy. The call sign (``Charlie'' in this example) identified the target talker; participants reported the associated color and number.}
\end{figure}
\FloatBarrier
\clearpage

\section*{Supplementary Material}

\FloatBarrier
\subsection*{Preservation of Binaural Cues}

A wearer wears a hearing aid at each ear, and each device processes its incoming audio independently to produce the signal played through its local speaker. For natural listening, these two models must jointly preserve the binaural cues the listener uses for spatial hearing. Here we characterize the distortion they introduce.

For every single-speaker recording in our real-world test set with the talker inside the boundary, spanning three rooms and multiple wearers, we compute the interaural phase and level differences between the reference microphones of the left and right devices, both on the input mixture and on the model output, and report the absolute change the model introduces (Supplementary Fig. 1). These recordings were made while participants were free to move their heads, so the binaural relationship is itself time-varying rather than fixed, which makes this a demanding test of cue preservation. To estimate the cues in the presence of motion, the comparison between input and output is made frame by frame rather than on a time-averaged cue. Cues are computed per STFT bin over speech-active frames only, since during pauses the phase relationship is set by noise, and bins are averaged into five bands weighted by binaural energy so that louder time-frequency bins carry more weight than quieter ones. Phase differences are wrapped to ±180 degrees before taking magnitude.

The model leaves the binaural cues largely intact. The median absolute change in ILD is below 0.8 dB in every band, against reported discrimination thresholds of roughly 1 to 2 dB \cite{ref45}, so level cues are preserved below threshold across the spectrum. The median absolute change in IPD is below 1.8 degrees in the bands below 1 kHz and below 3 degrees above it. \cite{ref46} measured the just-noticeable interaural time difference to be roughly 10 µs, which corresponds to 1.8 degrees of phase at 500 Hz and 3.6 degrees at 1 kHz, with the phase equivalent growing further at higher frequencies.

\begin{figure}[tbp]
\centering
\includegraphics[width=1.000\textwidth]{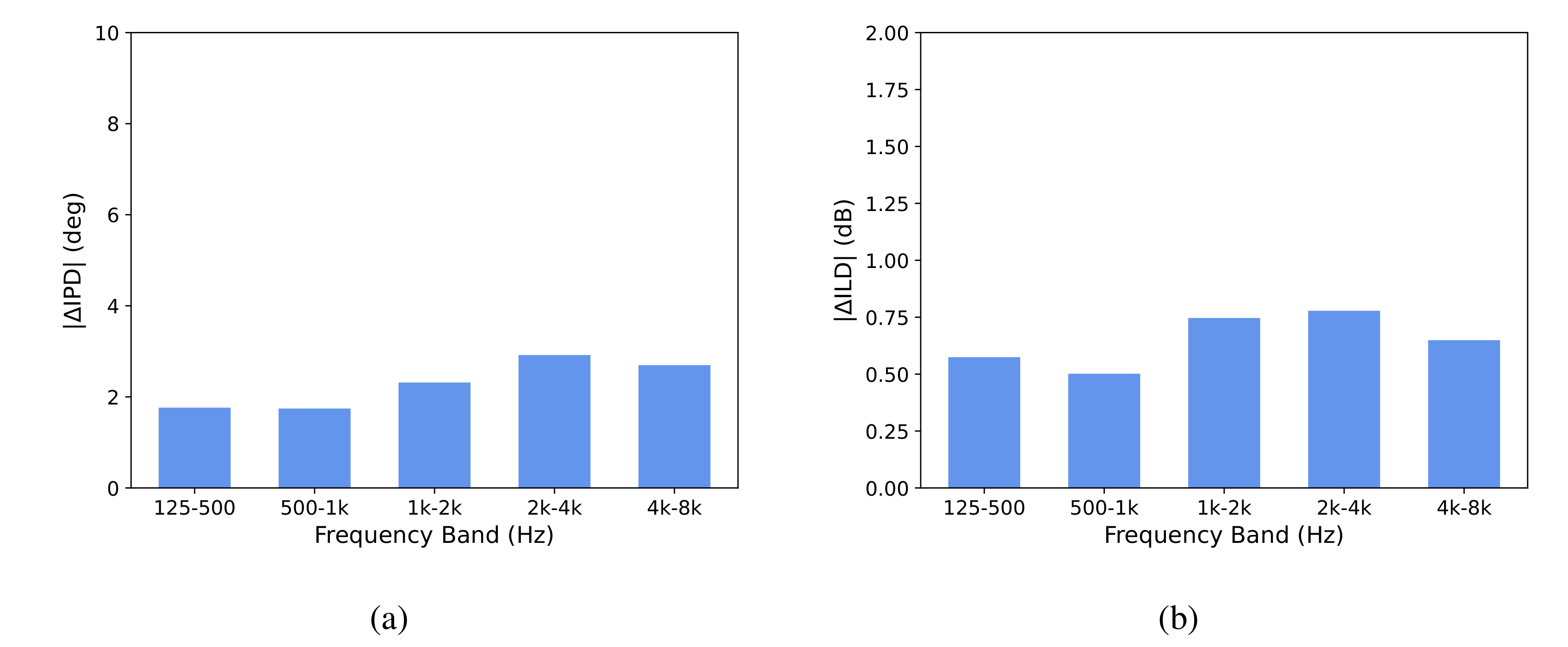}
\caption*{\textbf{Supplementary Figure 1:} Median absolute change introduced by the tiny model in (a) interaural phase difference and (b) interaural level difference, across five frequency bands.}
\end{figure}

\FloatBarrier
\subsection*{Robustness to Dynamic and Out-of-Distribution Conditions}

\subsubsection*{Wearer head motion}

Head motion changes the interaural cues the model relies on, and the stale peer channel corresponds to a slightly older head orientation than the local channels. To isolate this effect, the wearer was fitted with an inertial measurement unit (IMU) to measure head rotation rate and completed four motion conditions: slow rotation at 17.4 to 32.6 degrees per second (dps), medium at 35.0 to 68.0 dps, fast at 76.2 to 106.7 dps, and a discontinuous condition in which the wearer begins with their head stationary and turned to one side and rotates to the other side partway through the recording at a peak rotation rate of 175 to 306 dps, which changes the interaural level and phase relationships abruptly rather than gradually. We report single-source SNR for a talker inside the boundary and decay for a talker outside it, with the stationary condition marked for reference (Supplementary Fig. 2).

The model can handle some transient changes in head orientation. In the discontinuous condition, the interaural level and phase relationships change almost instantaneously, and the model’s output matches the stationary reference, at 21.1 dB SNR and 33.6 dB decay against 21.0 and 35.0 dB. This is also the more realistic of the motion conditions: in conversation, listeners turn their heads to face a new talker and then hold that orientation, rather than rotating continuously, so a rapid turn followed by a stable position is the pattern the system will encounter most often. The medium condition, at 35 to 68 dps, is likewise close to stationary at 16.9 dB SNR and 32.4 dB decay.

Performance is reduced under sustained continuous rotation, to 14.4 dB SNR and 26.2 dB decay in the slow condition and 9.7 dB and 23.7 dB in the fast condition. The model continues to discriminate near from far throughout, but with a smaller margin. What degrades performance is not the speed of any single head movement but rotation sustained over the entire utterance, a condition not represented in training. The model receives no IMU input. Explicit training data with continuous rotation, or IMU input, would be natural additions for the sustained-rotation use case.

\begin{figure}[tbp]
\centering
\includegraphics[width=1.000\textwidth]{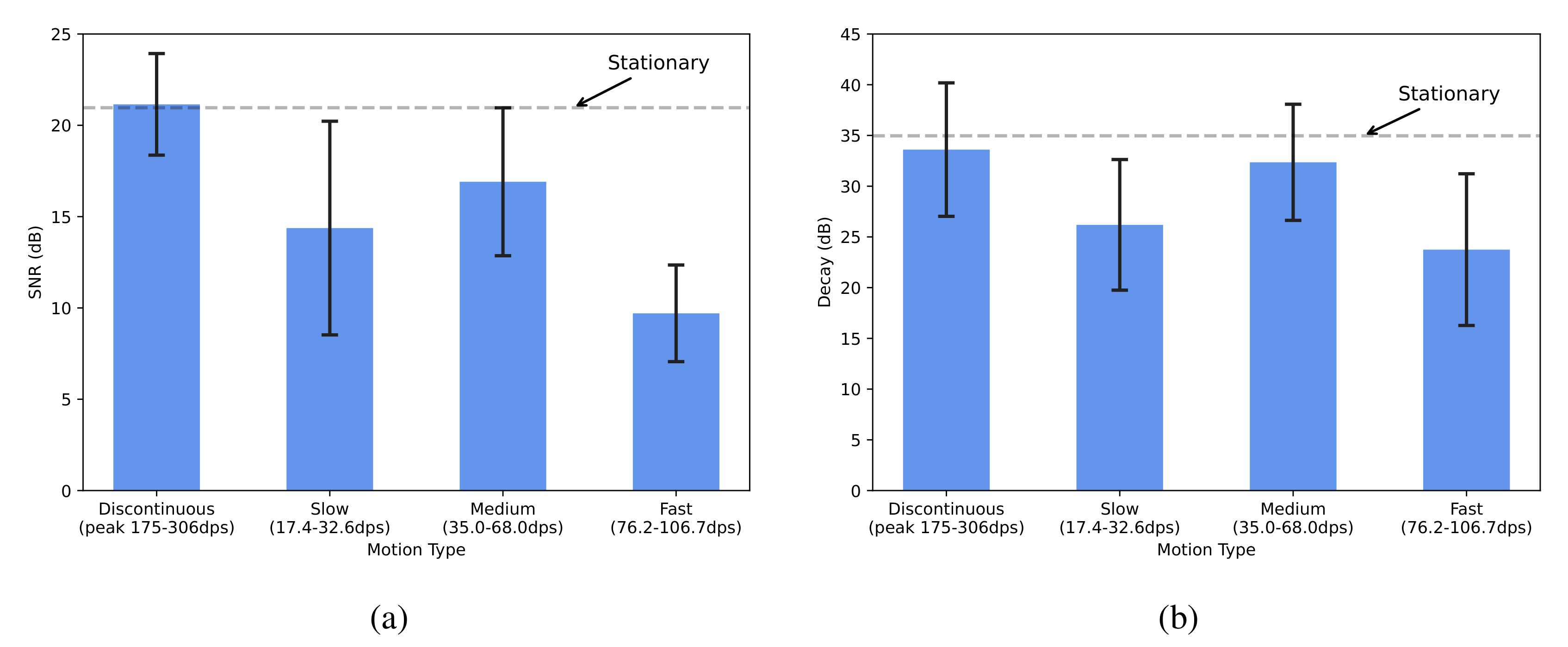}
\caption*{\textbf{Supplementary Figure 2:} Effect of wearer head motion in degrees per second (dps). (a) SNR for a talker inside the boundary and (b) decay for a talker outside it, across four head motion conditions. The dashed line marks the stationary reference.}
\end{figure}

\subsubsection*{Sources crossing the boundary}

To characterize how the model responds when a talker crosses the boundary, we recorded 20 walks in which a wearer moves toward or away from a stationary loudspeaker at approximately 0.3 m/s, crossing the 1.5 m boundary. During each walk we play 11 s of speech from one of 10 LibriSpeech test speakers in an unseen environment, with each recording used once for an inward walk and once for an outward walk. To recover distance over time, we placed a fiducial marker of known dimensions near the loudspeaker and had the wearer record a point-of-view video of each walk with a smartphone camera of known focal properties. We detect the marker in each frame, estimate its apparent size, and infer the distance to the loudspeaker over the course of the walk. The smartphone video and the hearing aid recording are synchronized by an initial chirp, which gives us distance as a function of time along the audio and therefore the instant at which the wearer crosses the boundary.

We divide the input and output audio into 200 ms non-overlapping chunks, discard silence chunks, and compute the suppression in each chunk as the power difference between the input and the model output. Chunks are binned by time relative to the boundary crossing, and for each bin with more than 11 chunks we take the median suppression as a data point. We fit a sigmoid to these data points for each direction of travel using least squares, solving for the plateau levels and the transition steepness, and plot the fitted curves alongside the binned medians (Supplementary Fig. 3).

The model handles this motion, but not instantaneously, and the shape of the two curves tells us how it makes its decision. If the model switched exactly at the boundary, both curves would cross their midpoint at the nominal crossing time. Instead, the two curves are offset in opposite directions.

The two curves intersect 1.17 s after the nominal crossing for the tiny model and 1.31 s for the large model. This intersection marks the point at which the model changes its classification of the talker.

The transition region, where suppression changes state from low to high or vice versa, is steeper and tighter for the large model than for the tiny model. We believe this is because the large model resolves distance more finely near the boundary: a talker need only be slightly past it before the model treats them as outside. This is consistent with its greater capacity to extract the cues that distinguish near from far.

We took no special steps to improve robustness to motion, and we would expect targeted training data containing sources that cross the boundary during an utterance to reduce this lag considerably.

\begin{figure}[tbp]
\centering
\includegraphics[width=1.000\textwidth]{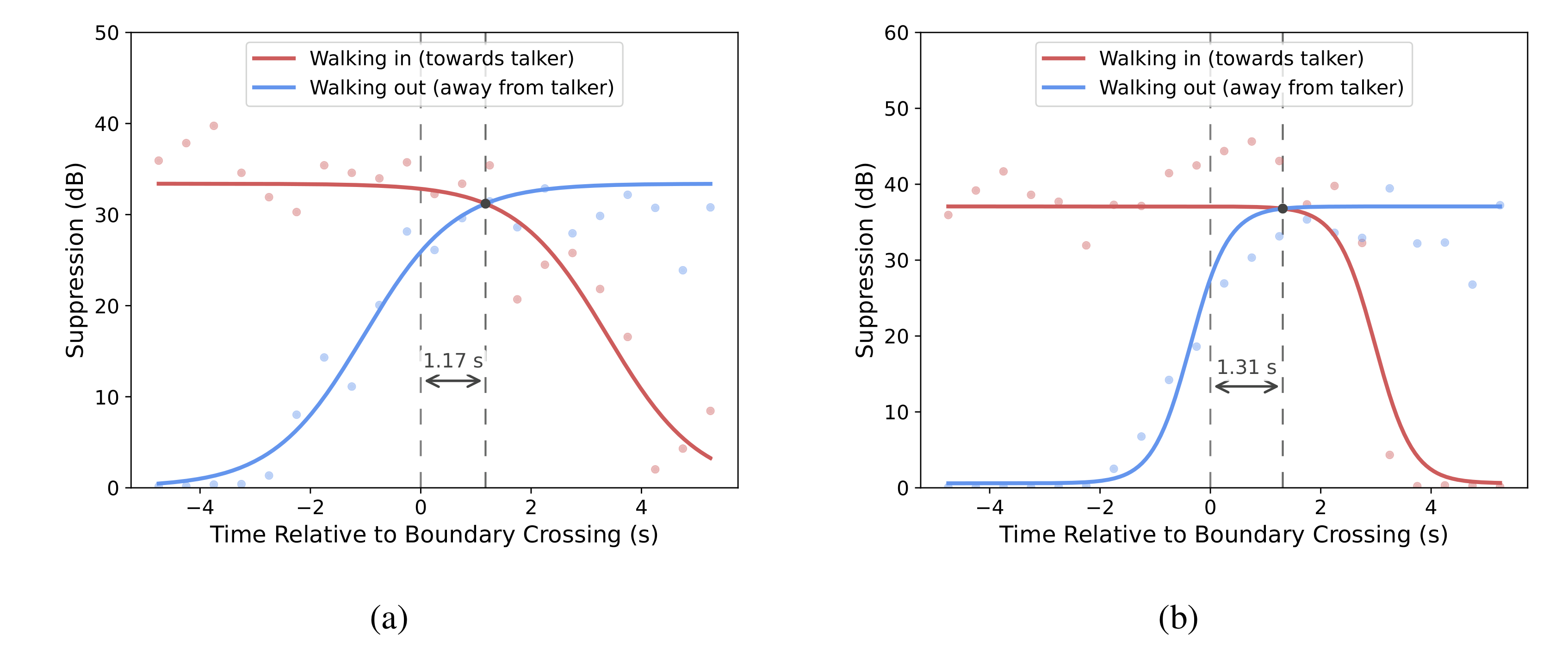}
\caption*{\textbf{Supplementary Figure 3:} Suppression as a function of time relative to the boundary crossing for a wearer walking toward and away from a stationary talker, for the (a) tiny and (b) large models. Points are binned medians, while curves are fitted sigmoids.}
\end{figure}

\subsubsection*{Behavior at the boundary}

We also analyze performance when the speaker is at the boundary. To do this, we recorded a single-speaker scenario at three distances, 70 cm, 150 cm, and 250 cm, corresponding to well inside the boundary, at the boundary, and well outside it. At each distance we played 11 seconds of speech from each of the same 10 LibriTTS test speakers, and processed each recording individually as a single-speaker case with no mixing. To quantify how stable the model’s decision is, we measure the flicker rate, defined as the rate at which the model switches between passing a talker through and suppressing them. We compute the envelope of the input and the output in 100 ms frames, and take the per-frame difference in dB as the suppression the model applied. We restrict the measurement to speech-active frames, defined as those within 40 dB of the peak input frame, since during pauses the suppression compares two noise floors and muting silence is not perceptible as flicker. We then binarize each frame as suppressed or passed using a 10 dB threshold, and count the transitions between the two states per second of speech. We show in Supplementary Fig. 4 one set of waveforms from the same speech recorded at different distances, along with their envelope and flicker rate.

At 70 cm the model passes the talker through consistently, at 0.02 Hz averaged over the 10 speakers, and at 250 cm it suppresses consistently, also at 0.02 Hz. At the boundary the average rate rises to 0.48 Hz, with individual recordings reaching 0.97 Hz. The waveforms show that at the boundary the talker is passed during some portions of the utterance and suppressed during others, rather than switching rapidly, so the speech is passed intermittently. This follows from the model applying a per-chunk decision with no explicit temporal hysteresis, so a talker whose distance cues are genuinely ambiguous produces an ambiguous decision. We would add that a talker standing at the boundary is not truly stationary, since small postural shifts move them a few centimeters either side of it over the course of an utterance, so some ambiguity at exactly this distance is expected rather than being purely a property of the model.

\begin{figure}[tbp]
\centering
\includegraphics[width=0.7\textwidth]{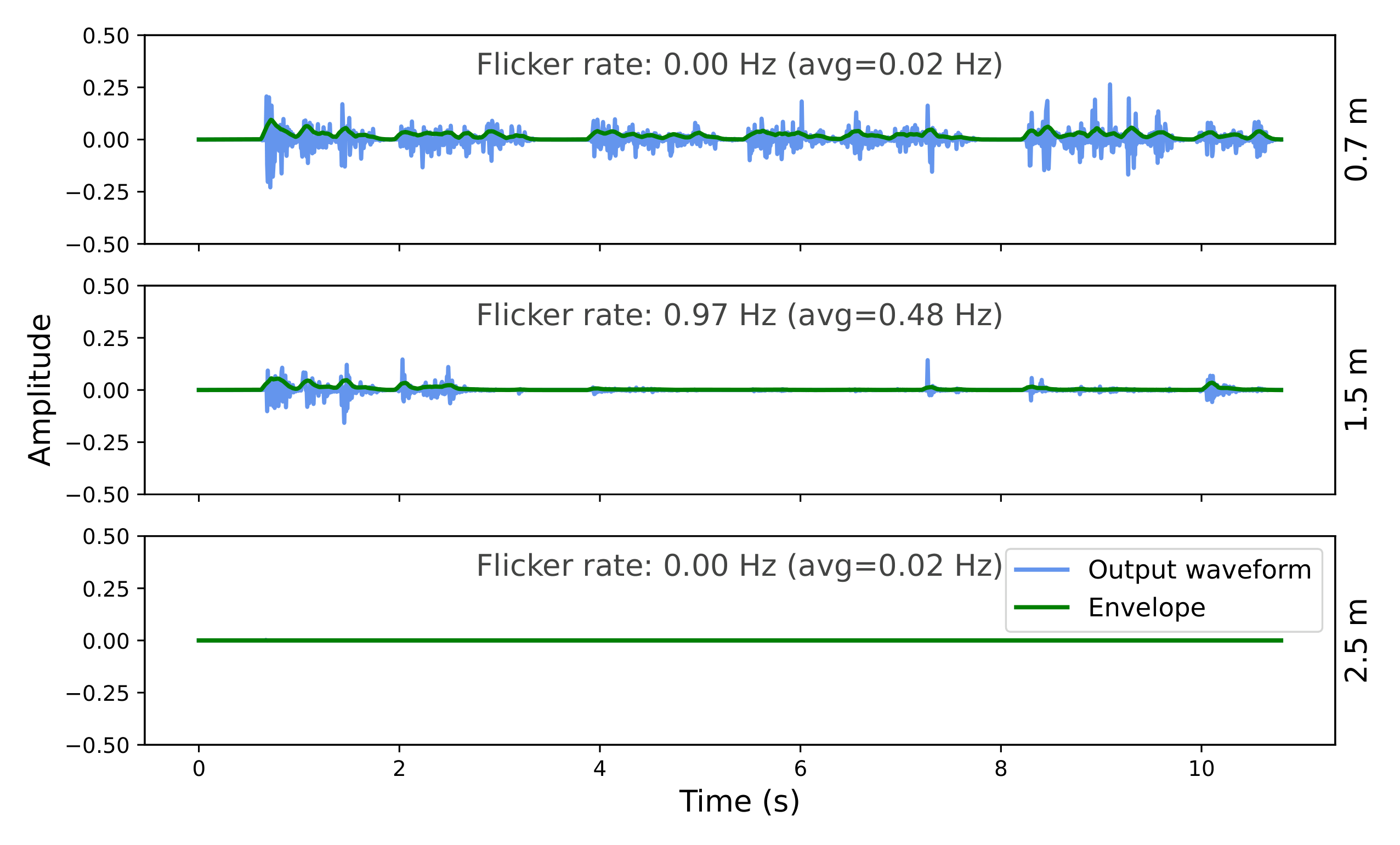}
\caption*{\textbf{Supplementary Figure 4:} Example waveforms of the same speech played at 70\,cm, 150\,cm, and 250\,cm, processed by our tiny model. At the boundary the envelope is intermittent and the flicker rate rises, reflecting the ambiguity of a source at the boundary radius.}
\end{figure}

\subsubsection*{Talker orientation}

Training data covered talker orientations within ±45° of the line joining the talker to the wearer, so the model saw talkers facing the listener’s general direction but not directly at them. To test beyond this range, we placed the loudspeaker at a set of orientations at 70 cm and 250 cm and played approximately 11 s of speech from each of 10 LibriTTS test speakers at each orientation, where 0° is the loudspeaker facing the wearer and 90° is the loudspeaker facing perpendicular to them. Each recording is processed alone, with no mixing. We report SNR for the talker at 70 cm, inside the boundary, and decay for the loudspeaker outside it at 250 cm (Supplementary Fig. 5).

Within the trained range, performance differences are not significant. Beyond it, the two cases diverge. A speaker inside the boundary begins to be suppressed at 90°, consistent with the model having seen no orientations past 45°. Suppression outside the boundary holds across orientations. The trained range reflects conversational behavior: a talker addressing the wearer faces their direction, if not directly at them, while 90° corresponds to a talker who has turned away. Extending training to wider orientations is an important future step.

\begin{figure}[tbp]
\centering
\includegraphics[width=1.000\textwidth]{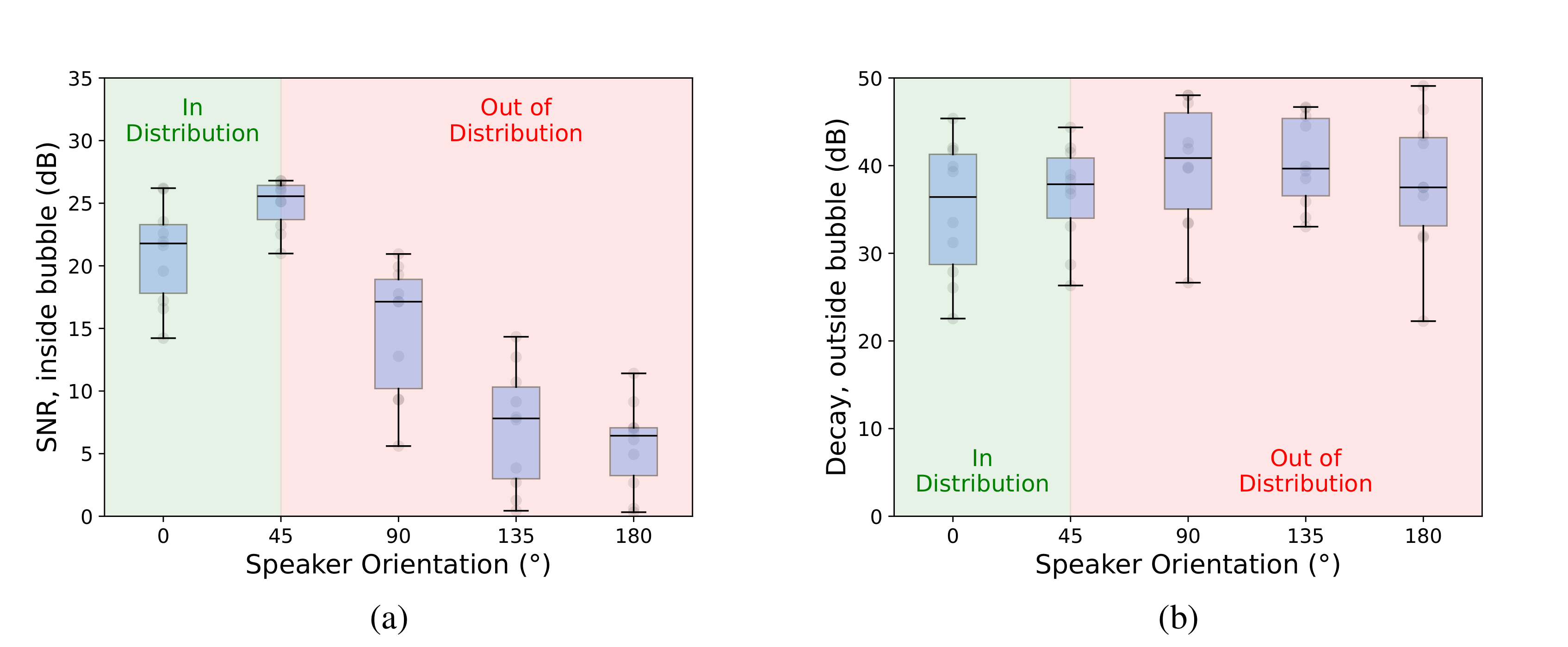}
\caption*{\textbf{Supplementary Figure 5:} Effect of speaker orientation. (a) SNR of the processed audio for a speaker at 70\,cm, inside the boundary, as a function of the speaker\textquoteright s orientation relative to the wearer. (b) Decay for a speaker at 250\,cm, outside the boundary. An orientation of 0° corresponds to the speaker facing the wearer directly; the shaded region marks the [$-45$°, $+45$°] range present in the training data.}
\end{figure}

\FloatBarrier
\subsection*{Ablation Studies with the Wireless Pipeline}

To isolate the contribution of each component of the wireless pipeline, we evaluate the tiny model under controlled degradations of the peer channel. Unless noted otherwise, all manipulations are applied at inference time to the trained models and the real-world test set, so each varies one factor while holding the architecture and training distribution fixed. Each degradation corresponds to removing one component of the pipeline: clock drift removes the synchronization protocol, and transmission jitter removes the jitter buffer.

\subsubsection*{Clock Drift}

The audio clocks on each device are derived from the external high-frequency oscillator of the BLE module (ISP2053), which is specified to ±40 ppm, so the clocks of a pair of devices can drift apart by up to 80 ppm. To characterize performance without our synchronization protocol, we simulate relative drift of 0, 40, and 80 ppm at elapsed times of 0 to 8 minutes. For each condition we compute the accumulated sample offset, shift the remote channel by the integer part, apply fractional delay filtering for the remainder, and resample the remote channel by the drift ratio. At 80 ppm the offset reaches roughly 38 ms after 8 minutes, larger than the link delay itself. Performance deteriorates over time, and faster at higher drift, falling from 7.1 dB to 1.7 dB after 8 minutes at 80 ppm (Supplementary Fig. 6). Our protocol holds the offset within one sample (Fig. 3B), which is what maintains performance over extended use.

\begin{figure}[tbp]
\centering
\includegraphics[width=0.6\textwidth]{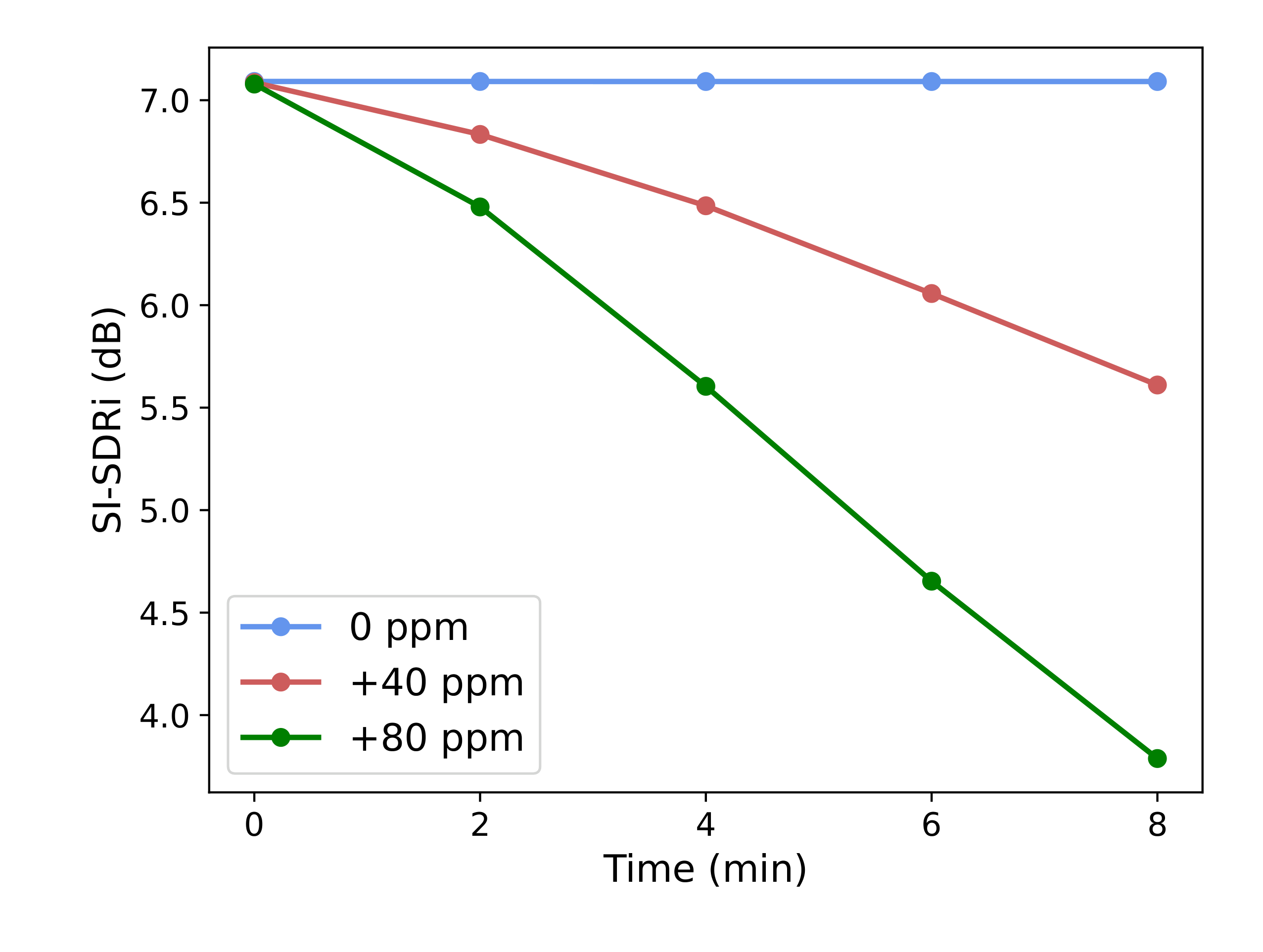}
\caption*{\textbf{Supplementary Figure 6:} Effect of clock drift. SI-SDRi of the 36\,ms model as a function of elapsed time at relative drift rates of 0, 40, and 80\,ppm, simulated by shifting and resampling the remote channel by the accumulated offset. The synchronization protocol holds this offset within one sample in deployment.}
\end{figure}

\subsubsection*{Packet Loss}

In line with the deployed firmware, we divide the remote channel into 6 ms packets, drop each independently with a fixed probability, and replace dropped packets with zeros. Performance is robust to moderate loss, with SI-SDRi falling by less than 0.2 dB at 10\% loss and by 0.4 dB at 25\%, well beyond the loss rates observed on our link (Supplementary Fig. 7). Degradation becomes noticeable at 50\% loss (1.1 dB) and severe at 100\%, where the remote channel is entirely zeros and SI-SDRi drops to 1.75 dB. This is well below a model trained without information sharing (Fig. 4G), so a zeroed remote channel is worse than no remote channel; in deployment, a sustained link loss should trigger a fall-back to a local-only model rather than continuing with silence on the remote input.

\begin{figure}[tbp]
\centering
\includegraphics[width=0.6\textwidth]{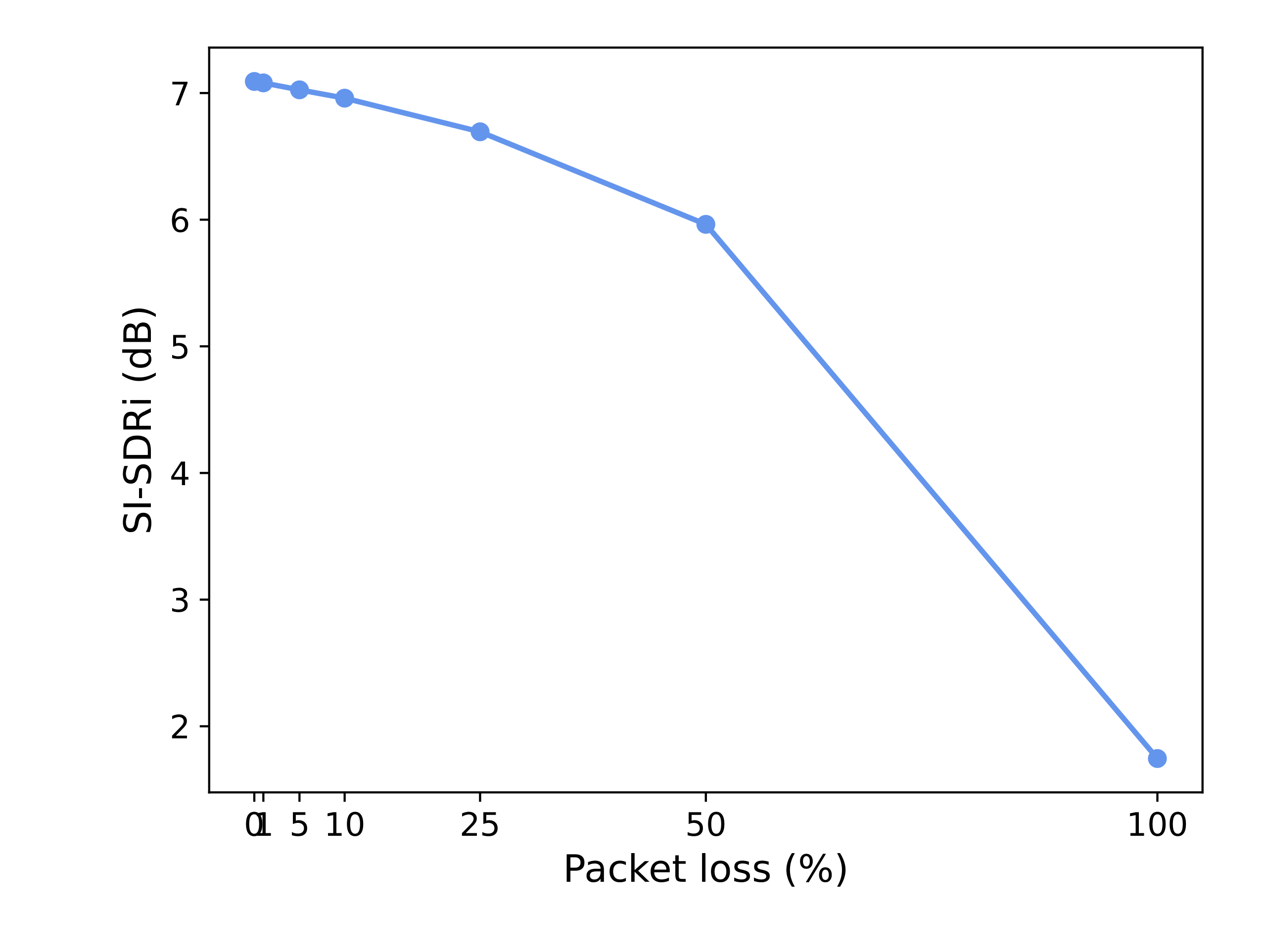}
\caption*{\textbf{Supplementary Figure 7:} Effect of packet loss. SI-SDRi of the 36\,ms model as a function of the fraction of 6\,ms remote-channel packets dropped, with dropped packets replaced by zeros. Performance is robust up to 25\% loss and falls to 1.75\,dB at 100\%, below a model without information sharing.}
\end{figure}

\subsubsection*{Jitter}

Performance decreases as jitter increases, and more steeply at smaller T, where the same jitter is a larger fraction of the delay and the remote channel deviates further from what the model was trained on (Supplementary Fig. 8). This supports the buffer design: a deterministic delay enforced in the receiver is preferable to a variable one.

\begin{figure}[tbp]
\centering
\includegraphics[width=0.5\textwidth]{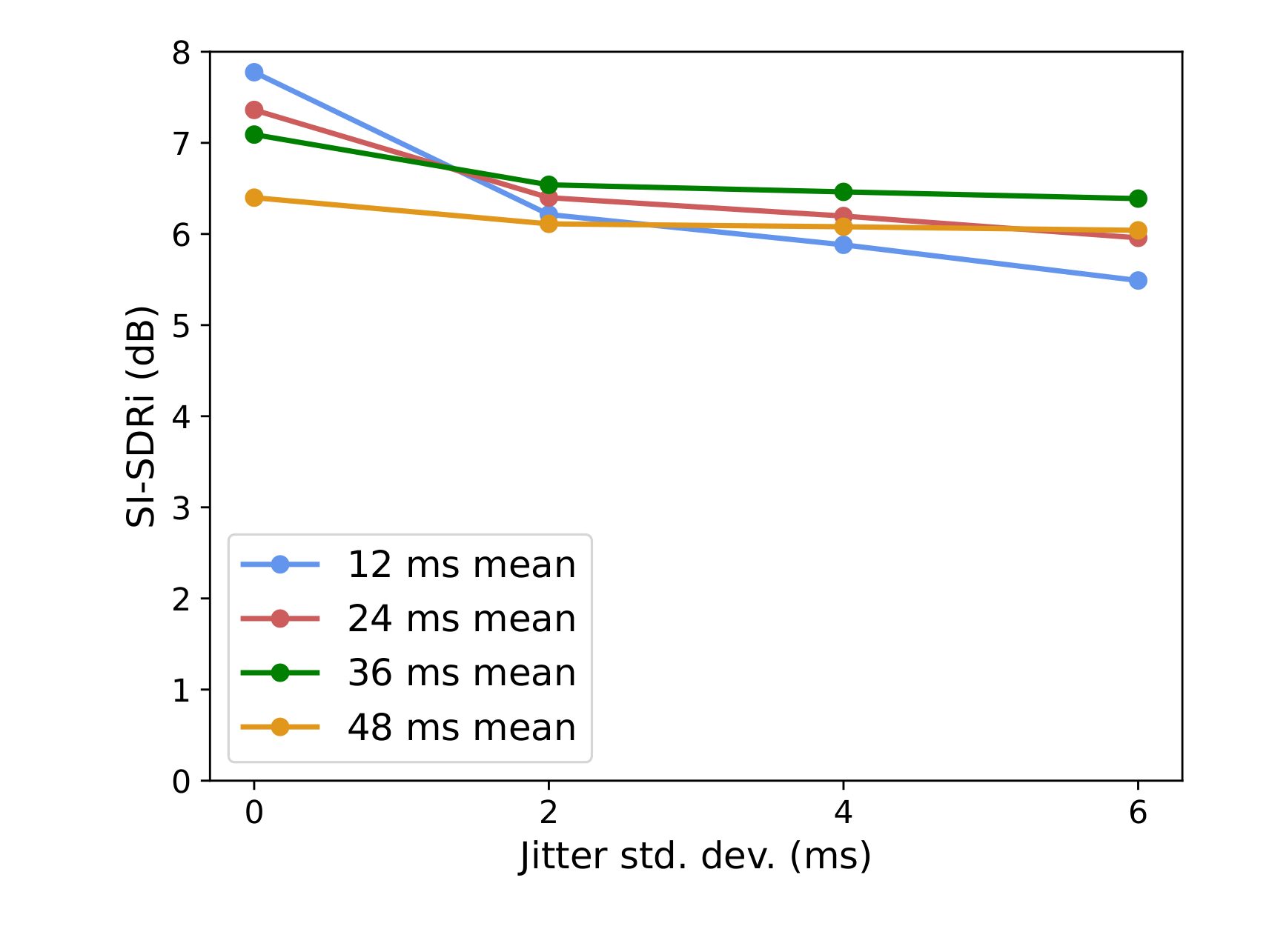}
\caption*{\textbf{Supplementary Figure 8:} Effect of transmission jitter without the jitter buffer. SI-SDRi as a function of jitter standard deviation for links with mean delays of 12, 24, 36, and 48\,ms. The receiver always presents the most recently arrived packet.}
\end{figure}

Together, these ablations show that the peer channel contributes substantially to separation performance, and that the synchronization protocol and jitter buffer are both needed to keep it doing so. The contribution is robust to packet loss up to 25\% but not to uncorrected clock drift.

\FloatBarrier
\subsection*{Startup and Pairing Procedure}

On startup, devices assume fixed roles: the secondary (left ear device) advertises over BLE while the primary (right ear device) scans and connects to the first discovered peer. After pairing, each device stores its peer’s address in non-volatile memory so that subsequent startups connect directly without re-scanning. Once the devices are paired, the primary device can optionally start BLE advertising to connect to an external controller device, such as a smartphone. The BLE connection between the devices allows them to stream the audio data.

\FloatBarrier
\subsection*{Audio Acquisition and Playback Details}

Incoming PDM audio on the GAP9 is clocked at 3.072 MHz, and we use an 8th order cascaded integrator-comb (CIC) filter with 2 samples per stage and a decimation ratio of 64 to obtain 32-bit 48 kHz audio samples. The PDM lines on the GAP9 can record two channels (left and right) per data line, with two available data lines, for a maximum of 4 microphones. Here, we use 3 microphones and leave the 4th channel unused. CIC filters are known to have a poor frequency response at higher frequencies, so we apply a compensation filter to each microphone channel to flatten the frequency response. Finally, we downsample all microphones channels to 16 kHz before they are utilized by the GAP9’s main CPU. Likewise, the neural network outputs 16 kHz audio, which is upsampled to 48 kHz before it is written to the speaker DAC.

\FloatBarrier
\subsection*{Wireless Transmission Delay Measurement Details}

The one-way transmission delay is estimated as half the round-trip time for a 205-byte packet – the same size used to transmit actual audio data during deployment. Every 6 ms, the BLE module on the primary device enqueues a packet with a unique ID from the application core to be sent to the paired device. The paired device then simply retransmits the same packet. Once the primary device received this retransmitted packet, it measure the elapsed time since the packet was sent and the one-way transmission delay is calculated. The primary device transmits 200 packets over the course of the experiment. The experiment is conducted while a person is wearing the hearing aids.

\FloatBarrier
\subsection*{Time-synchronization Offset Measurement Details}

Recorded audio is comprised of audio from the local microphones as well as the microphones shared over the wireless link. To measure drift, we capture 3 s of audio from the devices approximately every 20 s, during which a nearby speaker emits a short chirp. We use cross correlation to determine the difference in time of the chirp start as recorded at the first local channel and at the remote channel. Under perfect synchronization, this offset remains constant. The synchronization offset reported corresponds to the deviation (in absolute value) of this offset from its initial measured value in the first chirp.

\FloatBarrier
\subsection*{Perception study design}

This study was approved by the UW Institutional Review Board (STUDY00018443). All in-person participants provided informed consent prior to participation, and an IRB exemption was obtained for the online groups. Four cohorts were tested. Normal-hearing group 1 (n = 102, online) compared the unprocessed mixture with the tiny and large models. Normal-hearing group 2 (n = 112, online) compared the unprocessed mixture with the tiny model and MossFormer2. Hearing loss group 1 (n = 20, in person) compared the unprocessed mixture with the large model. Hearing loss group 2 (n = 22, in person) compared the unprocessed mixture with the tiny model, with individually prescribed amplification applied to all stimuli, and additionally completed a subjective block. Both normal-hearing groups were tested in two masking conditions; both hearing loss groups were tested in the babble masking condition only.

\FloatBarrier
\subsection*{Participants}

\noindent \textbf{Normal-hearing groups (online):} We recruited participants aged 18 to 60 years through the Prolific online platform; 118 completed group 1 and 125 completed group 2. Inclusion criteria specified self-reported normal hearing, English language proficiency, and residence in the United States. All participants completed a headphone screening test using the established Woods procedure \cite{ref47} to verify appropriate audio equipment and listening conditions. The Woods test presents antiphasic pure tones to confirm participants are using stereo headphones rather than loudspeakers, ensuring reliable binaural presentation. Participants were compensated \$4.50 for sessions lasting approximately 25 minutes. Sex and gender were not recorded for the online cohorts. We excluded 16 participants in group 1 and 13 in group 2 under the criteria given under Procedure, leaving 102 analyzed in group 1 and 112 in group 2.

\noindent \textbf{Hearing loss group 1 (in-person):} We recruited 20 individuals (11 female, 9 male; ages 38–85 years, mean = 71.2 ± 11.6 years) from University of Washington Otology and Audiology clinics. Inclusion required documented bilateral sensorineural hearing loss with pure-tone thresholds exceeding 25 dB HL at one or more audiometric frequencies (250–8000 Hz). Hearing status was verified through pure-tone audiometry and speech audiometry conducted by a licensed audiologist. Better-ear pure-tone averages (PTA; mean of thresholds at 500, 1000, and 2000 Hz) ranged from 6.7 to 56.7 dB HL (mean = 29.6 ± 13.9 dB HL). Twelve participants had better-ear PTAs exceeding 25 dB HL (8 mild, 3 moderate, 1 moderately severe); the remaining eight had speech-frequency PTAs in the normal range but met inclusion criteria on the basis of elevated high-frequency thresholds. Audiometric configurations were predominantly sloping (17 of 20 participants), with mean thresholds rising from 26 dB HL at 500 Hz to 68 dB HL at 8000 Hz. Word recognition scores ranged from 56\% to 100\% (mean = 89\%). No participants were excluded. Participants were compensated \$15 for sessions lasting approximately 30 minutes and were tested without personal hearing aids.

\noindent \textbf{Hearing loss group 2 (in-person):} We recruited 22 individuals (14 female, 8 male; ages 51–98 years, mean = 81.5 ± 10.0 years) from University of Washington Otology and Audiology clinics, under the same inclusion criteria as group 1. Hearing status was verified through pure-tone audiometry and speech audiometry conducted by a licensed audiologist. Better-ear PTAs ranged from 11.7 to 61.7 dB HL (mean = 35.5 ± 14.1 dB HL). Sixteen participants had better-ear PTAs exceeding 25 dB HL (9 mild, 5 moderate, 2 moderately severe); the remaining six had speech-frequency PTAs in the normal range but met inclusion criteria on the basis of elevated high-frequency thresholds. Audiometric configurations were predominantly sloping (21 of 22 participants), with mean thresholds rising from 29 dB HL at 500 Hz to 70 dB HL at 8000 Hz. Word recognition scores ranged from 30\% to 100\% (mean = 86\%) and were unavailable for two participants. No participants were excluded. Participants were compensated \$15 for the session and were tested without personal hearing aids.

\subsubsection*{Stimuli and Acoustic Configuration}

\noindent \textbf{Speech materials:} We used Coordinate Response Measure (CRM) sentences \cite{ref25} as target speech stimuli. CRM sentences follow the structure “Ready [call sign] go to [color] [number] now” (e.g., “Ready Charlie go to blue four now”), allowing objective scoring of color-number combinations while controlling for linguistic complexity and duration (see Extended Data Fig. 2). The target was spoken by a single female talker throughout, and the interfering talkers were likewise held constant; only the spoken content varied across trials. The number “seven” was excluded from the response set because it is the only disyllabic number in the corpus, leaving four colors and seven numbers, or 28 color-number combinations. Target sentences used one of two call signs, “Charlie” and “Ringo”, crossed with all 28 combinations, giving 56 unique mixtures per masking condition, each presented once. Participants were instructed to report the color and number following either target call sign. Interfering sentences never used a target call sign, and their colors and numbers differed from the target’s on every trial, so each response was unambiguous. The same 56 mixtures were presented in every processing condition, so conditions differed only in processing.

\noindent \textbf{Acoustic recording configuration:} Audio stimuli were recorded using our hearing aid hardware, worn by a human listener in an acoustic environment. Target speech and interfering maskers were presented from co-directional loudspeakers (same azimuth and elevation relative to the hearable wearer), with the target positioned at 70 cm from the wearer and interfering sources positioned at 250 cm. The distance-augmentation radius was set to 150 cm, creating a spatial zone that included the target speech while excluding the interfering sources. The recorded audio (both unprocessed mixture and processed outputs) was then presented to study participants over headphones for perceptual testing.

\noindent \textbf{Masking conditions:} We employed two masking paradigms:

\noindent \textit{Babble masking:} Multi-talker babble noise plus one co-directional CRM interfering speaker.

\noindent \textit{Two-speaker masking:} Two co-directional CRM interfering speakers (no babble).

\noindent \textbf{Processing conditions} We tested four processing states. Not every cohort received every state; the assignments are given under Procedure.

\noindent \textit{Mixture:} Unprocessed audio containing target speech and maskers.

\noindent \textit{Tiny model:} Audio processed by the tiny real-time model running on our current hardware.

\noindent \textit{Large model:} Audio processed by a larger model that could potentially run on future hardware.

\noindent \textit{MossFormer2 (SE):} Audio processed by MossFormer2, a large non-causal speech enhancement model, run offline on a GPU via the ClearerVoice-Studio toolkit \cite{ref48}. We use the MossFormer2\_SE\_48K checkpoint, resampling the input to 48 kHz before processing and back to 16 kHz afterward.

\noindent \textbf{Amplification:} Stimuli presented to hearing loss group 2 were amplified according to each participant’s own audiogram. For each ear, real-ear insertion gain (REIG) was prescribed by the National Acoustic Laboratories Revised, Profound (NAL-RP) formula, computed from the measured air-conduction thresholds with a port of the openMHA (v4.18.1) NalRP implementation and verified against the published NAL-R formula \cite{ref49}. NAL-RP applies the NAL-R base gain and adds the severe-loss modification \cite{ref50} when the three-frequency average (3FA) of thresholds at 500, 1000, and 2000 Hz exceeds 60 dB HL, with a further correction when the 2000 Hz threshold reaches 95 dB HL. All 22 participants had measured, rather than interpolated, thresholds at the three 3FA frequencies.

The NAL-RP prescription was specified at 250, 500, 1000, 1500, 2000, 3000, 4000, and 6000 Hz, interpolated across the intervening frequencies, and limited to 50 dB in any band. The prescription was realized for each ear as a 1025-tap linear-phase finite impulse response filter and applied to the corresponding channel of the 16 kHz stimulus. The filter delivered insertion gain only, without a transducer reference equivalent threshold sound pressure level contour and without wide dynamic range compression. For each participant, the same per-ear filter was applied to the unprocessed mixture and to the tiny model output. A common headroom scalar was applied to the conditions within each trial, preserving the level relationship between conditions.

\FloatBarrier
\subsection*{Procedure}

\noindent \textbf{Normal-hearing groups (online):} Participants completed the experiment remotely using their own headphones in a quiet environment. The testing session consisted of:

\noindent \textit{Headphone screening:} Woods screening test was performed to verify stereo headphone use.

\noindent \textit{Practice/screening phase:} Participants completed a screening condition with unprocessed mixture audio (two-speaker masking in the same spatial configuration as the experimental conditions) using 28 CRM sentences to verify normal-range performance and minimize learning effects in subsequent conditions.

\noindent \textit{Experimental conditions:} Participants were randomly assigned to either the babble masking or two-speaker masking paradigm and completed testing in three processing conditions in randomized order. Group 1 completed the mixture, tiny model, and large model conditions. Group 2 completed the mixture, tiny model, and MossFormer2 conditions.

\noindent \textit{Inclusion criteria:} Complete data for the screening track and all three experimental conditions, and a threshold below 5 dB SNR on the screening track and on every experimental condition. The threshold criterion was set at 5 dB SNR because listeners requiring a more favourable signal-to-noise ratio than this to reach threshold, in an unsupervised online setting, cannot be distinguished from those with inadequate listening equipment or insufficient task engagement. The same criteria were applied to both groups. The criterion was applied to every track. Restricting it to the screening track and the unprocessed mixture, so that no participant was excluded on the basis of performance in a processed condition, retains three additional participants in group 1 and none in group 2, changes no reported conclusion, and moves every reported benefit by less than 0.5 dB.

\noindent \textbf{Hearing loss group 1 (in-person):} Participants were tested in a sound-attenuated booth using Sennheiser HD 280 Pro headphones with binaural presentation. Audio presentation level was set to a comfortable listening level by each participant prior to beginning the experiment. All participants completed the babble masking condition. The testing sequence consisted of:

\noindent \textit{Practice/screening phase:} Screening condition (unprocessed mixture audio with two-speaker masking, 28 CRM sentences).

\noindent \textit{Experimental conditions:} Mixture and large model were presented in randomized order.

\noindent \textbf{Hearing loss group 2 (in-person):} Participants were tested in a sound-attenuated booth using Sennheiser HD 280 Pro headphones with binaural presentation, following the same sequence as group 1, with two differences. All stimuli were amplified according to each participant’s own audiogram (see Amplification), and the mixture and tiny model conditions were presented in randomized order.

\noindent \textit{Subjective block:} After the adaptive procedure, participants rated listening effort and sound quality and reported a preference, using the same babble masking scene as the adaptive conditions. Ratings were collected at two fixed signal-to-noise ratios, −1 dB and +2 dB. Listening effort was rated on the 13-point Effort Scaling Categorical Units scale \cite{ref51,ref52}, with the prompt “How much effort does it require for you to follow the speaker?” The scale has been applied in listeners with hearing loss \cite{ref53}. Sound quality was rated on a 5-point absolute category rating scale. Participants completed five rating trials per processing condition at each signal-to-noise ratio, preceded by practice trials. Preference was assessed by two-alternative forced choice, two trials at each signal-to-noise ratio, with the side of presentation counterbalanced. Throughout the subjective block, conditions were presented in randomized order and were unlabelled, so participants rated effort and quality and expressed a preference without knowing which condition they were hearing.

\noindent \textbf{Speech Reception Threshold Measurement.} We measured Speech Reception Thresholds (SRTs) using an adaptive 2-down-1-up procedure \cite{ref54}, which converges to 70.7\% correct response rate. The target was presented at a fixed level and the signal-to-noise ratio was adjusted by scaling the maskers, taken together. The SNR was decreased after two consecutive correct responses (both color and number identified correctly) and increased immediately after any incorrect response (at least one word incorrectly identified). A reversal was defined as a change from a correct to an incorrect response, or from an incorrect to a correct response. The procedure began at 0 dB SNR and used the following adaptive step sizes, applied from the trial on which the reversal occurred: \textit{First 2 reversals:} 4 dB, \textit{Reversals 3-4:} 2 dB, \textit{Reversals 5-6:} 1 dB, and \textit{Remaining reversals:} 0.5 dB.

The SNR was constrained to the range −20 to +19.5 dB. Each condition consisted of 56 CRM sentences. The SRT was calculated as the average SNR of the final 6 reversals. All conditions achieved at least 6 reversals for all participants. Participants were instructed to identify the color and number from the target talker’s CRM sentence on each trial. A response was scored as correct only if both the color and number were correctly identified.

\subsubsection*{Statistical Analysis}

For each normal-hearing group we performed repeated-measures analysis of variance (ANOVA) with processing condition as the within-subject factor, separately for each masking type (babble, two-speaker). The three levels were the unprocessed mixture, the tiny model, and the large model for group 1, and the unprocessed mixture, the tiny model, and MossFormer2 for group 2. Post-hoc pairwise comparisons were conducted using paired t-tests with Bonferroni correction across the three comparisons within each masking type.

For each hearing loss group, which completed only the babble masking condition with two processing conditions, we used paired t-tests, with the Wilcoxon signed-rank test as a distribution-free confirmation. Group 1 compared the unprocessed mixture with the large model and group 2 compared the unprocessed mixture with the tiny model, so the two groups are reported separately and are not compared with one another. The benefit of the large model in hearing loss group 1 was compared with the benefit in the normal-hearing babble condition of group 1 using Welch’s t-test, the two conditions in which the same model was tested without amplification.

For both hearing loss groups we examined whether degree of hearing loss moderated benefit, by correlating the SRT improvement with better-ear pure-tone average (mean of thresholds at 500, 1000, and 2000 Hz) and with better-ear word recognition score, and by comparing participants with speech-frequency thresholds in the normal range against those with elevated thresholds using the Mann–Whitney test.

Listening effort and sound quality ratings in hearing loss group 2 were analysed separately at each of the two fixed signal-to-noise ratios, without collapsing across level, using the Wilcoxon signed-rank test and reported as rank-order rather than as differences in scale magnitude. Preference was summarized as the proportion of trials on which the tiny model was chosen and tested with a participant-level binomial sign test, counting each participant once according to the condition preferred on a majority of their trials and retaining participants with no preference. Preference was pooled across the two signal-to-noise ratios rather than analysed separately, since only two preference trials were collected at each level and a majority verdict over two trials cannot resolve a split.

Mauchly’s test indicated that the assumption of sphericity was met in the two group 1 analyses, the babble masking condition (W = 0.956, $\chi^2$(2) = 2.20, p = .333) and the two-speaker masking condition (W = 0.998, $\chi^2$(2) = 0.09, p = .955), and violated in both group 2 analyses, the babble masking condition (W = 0.884, $\chi^2$(2) = 6.76, p = .034) and the two-speaker masking condition (W = 0.879, $\chi^2$(2) = 6.86, p = .032). Where sphericity was violated we report Greenhouse-Geisser corrected degrees of freedom and p values. Statistical significance was set at α = 0.05 for all tests. Effect sizes are reported as partial eta-squared ($\eta^2_p$) for ANOVA and Cohen’s $d_z$ (= $t/\sqrt{n}$) for within-subjects pairwise comparisons. The correlation analyses had 80\% power to detect effects of |r| $\geq$0.59 at α = .05 with the 20 participants of hearing loss group 1 and |r| $\geq$0.57 with the 22 participants of group 2, confirming that neither analysis was powered to detect moderate correlations. All analyses were performed using Python (SciPy, NumPy, Matplotlib).

\end{document}